\documentclass[journal]{IEEEtran}

\usepackage[T1]{fontenc}
\usepackage[utf8]{inputenc}
\usepackage{amsmath,amssymb}
\usepackage{bm}           
\usepackage{graphicx}
\usepackage{array}
\usepackage{cite}
\usepackage{url}
\usepackage[colorlinks=true,linkcolor=blue,citecolor=blue,urlcolor=blue]{hyperref}
\usepackage[font=footnotesize]{caption}
\usepackage[table]{xcolor}
\definecolor{myblue}{RGB}{217,226,243}

\usepackage{subcaption}

\begin{document}
\bstctlcite{BSTcontrol}
\setlength{\belowdisplayskip}{5pt} 
\setlength{\belowdisplayshortskip}{5pt}
\setlength{\abovedisplayskip}{5pt} 
\setlength{\abovedisplayshortskip}{5pt}


\title{Physical-Layer Security for IoT with Movable, Fluid, and Pinching Antennas: A Space--Time--Information Perspective}

\author{%

    Thuan Van Le, Nguyen Cong Luong, Duc-Tan Tran, Thai-Hoc Vu, Trong-Dai Hoang,~\IEEEmembership{Student Member,~IEEE},
    Vo Nguyen Quoc Bao,~\IEEEmembership{Senior Member,~IEEE}, Ngo~Hoang~Tu,~\IEEEmembership{Member,~IEEE}, and Huy~T.~Nguyen,~\IEEEmembership{Member,~IEEE}
    \thanks{Thuan Van Le and Duc-Tan Tran are with the Faculty of Electrical and Electronic Engineering, Phenikaa School of Engineering, Phenikaa University, Hanoi 12116, Vietnam (e-mail: thuan.levan@phenikaa-uni.edu.vn; tan.tranduc@phenikaa-uni.edu.vn).}
    \thanks{Nguyen Cong Luong is with the Phenikaa School of Computing, Phenikaa University, Hanoi 12116, Vietnam (e-mail: luong.nguyencong@phenikaa-uni.edu.vn).}
    \thanks{Thai-Hoc Vu is with the Faculty of Electrical Engineering and Computer Science, VSB-Technical University of Ostrava, 17. Listopadu 2172/15, 708 00, Ostrava, Czechia (e-mail: thai.hoc.vu@vsb.cz).} 
    \thanks{Trong-Dai Hoang is with the Global Big Data Technologies Centre, University of Technology Sydney, Ultimo, NSW 2007, Australia (e-mail: trongdai.hoang@uts.edu.au).}
    \thanks{Vo Nguyen Quoc Bao, Ngo Hoang Tu, and Huy T. Nguyen are with the Faculty of Information Technology, Van Lang School of Technology, Van Lang University, Ho Chi Minh City 70000, Vietnam (e-mail: bao.vnq@vlu.edu.vn; tu.nh@vlu.edu.vn; huy.nt@vlu.edu.vn). (\textit{Corresponding author: Huy T. Nguyen.})}
}

\maketitle

\begin{abstract}
Internet of Things (IoT) links are hard to protect by conventional means.
Devices cannot afford heavy cryptography or large antenna arrays,
eavesdroppers are passive, and dense deployments place them close to
legitimate receivers, which is exactly where fixed-array physical-layer
security (PLS) is weakest. Movable antennas (MAs), fluid antenna systems
(FAS), and pinching-antenna systems (PASS) change this premise by making the
radiating position a design variable, so that the channel itself, and not only
the transmitted signal, can be shaped against an adversary. This survey argues
that the security value of such spatial reconfiguration is not set by how far
an antenna can move but by three mismatches between the defender and the
adversary: the spatial scale of the feasible set relative to the
receiver--eavesdropper separation, the reconfiguration time relative to channel
and adversary dynamics, and the information each side holds about the other.
We use this space--time--information view to read the MA, FAS, and PASS
security literature on eavesdropping, covert communication,
jamming, secure sensing, and key generation. Simple simulations make the axes
concrete. With the eavesdropper 0.2\,m from the receiver, position control
alone raises the secrecy rate of a fixed radiator by up to 8.3 times, whereas
15\,dB of extra transmit power adds only 0.07\,bit/s/Hz, and a larger movement
region degrades a design whose eavesdropper-angle uncertainty is not
calibrated. The same three ingredients decide whether an adversary can turn
reconfiguration against the defender, and they yield IoT-specific design rules
and open problems.
\end{abstract}


\section{Introduction}

\subsection{Motivation}
\IEEEPARstart{T}{he} Internet of Things (IoT) connects billions of low-cost
sensors, actuators, and machines whose traffic crosses an open radio channel
\cite{PLS_IoT_Mukherjee2015,PLS_Framework_IoT2019,PLS_Foundation_Mucchi2021}.
Protecting it with upper-layer cryptography costs key management, computation,
and protocol overhead, which a battery-powered sensor or a millisecond control
loop can rarely afford \cite{PLS_IoT_Mukherjee2015,PLS_Foundation_Ara2024}.
Physical-layer security (PLS) adds a complementary layer that draws protection
from the propagation medium, using channel randomness, spatial selectivity, and
receiver noise to bound what an unauthorized party can learn, to hide a
transmission, or to withstand interference
\cite{PLS_Foundation_Shiu2011,PLS_Foundation_Lv2024}.

IoT deployments, however, place PLS in an unfavorable regime. Devices
carry one or a few antennas, so the spatial degrees of freedom (DoF) on which
multi-antenna secrecy designs rely are scarce. Eavesdroppers are passive and
reveal no channel state information (CSI). Dense deployments in factories,
warehouses, and homes can put a potential eavesdropper close to the legitimate
receiver, where the two channels are similar. Secure beamforming, artificial
noise (AN), and cooperative jamming optimize what is sent over channels that
the environment and antenna positions frozen at manufacture have already
fixed, so the secrecy they deliver is bounded by how different those channels
already are.

Spatially reconfigurable antennas (SRAs) remove that bound by making the
channel a design variable. A movable-antenna (MA) transceiver translates or
rotates its elements within a few wavelengths, a fluid antenna system (FAS)
activates one of many closely spaced ports or pixels in a compact aperture,
and a pinching-antenna system (PASS) radiates from controllable points along a
dielectric waveguide that may span a room
\cite{FAS_Foundation_Wong2021,PASS_Foundation_Liu2026,MA_Survey_Ma2026}. By
reshaping fading, spatial correlation, path loss, or wavefront curvature, the
legitimate side can strengthen the legitimate receiver (Bob) while suppressing
the eavesdropper (Eve), hide a transmission from a warden, or bring the
radiator closer to Bob than to any eavesdropper. The same capability raises
new questions. Mechanical movement is slower than electronic switching, small
position errors erode narrow spatial gains, and adversaries can deploy SRAs in
their own receivers or jammers \cite{MA_Secrecy_Maghrebi2025}.

\subsection{Related Surveys and the Missing Question}
Table~\ref{tab:related_surveys} positions this article against five groups of
prior work. General PLS tutorials cover information-theoretic foundations,
multi-antenna and relay techniques, and multiple-access security
\cite{PLS_Foundation_Shiu2011,PLS_Foundation_UdDin2018,PLS_Foundation_Mucchi2021,PLS_Foundation_Lv2024},
and IoT-oriented overviews emphasize low-complexity and energy-efficient
schemes, authentication, and key generation
\cite{PLS_IoT_Mukherjee2015,PLS_Framework_IoT2019}. All of them assume
antennas whose positions never change. Surveys of reconfigurable intelligent
surface (RIS)-assisted PLS place the control on a surface in the environment
\cite{RIS_Foundation_Kaur2024,RIS_Foundation_Khoshafa2025}, and surveys of
secure integrated sensing and communications (ISAC) address the conflict
between illuminating a target and protecting data
\cite{ISAC_Foundation_Matsumine2025}. Tutorials on FAS
\cite{FAS_Foundation_New2025,FAS_Foundation_Hong2026}, PASS
\cite{PASS_Foundation_Liu2026,PASS_Foundation_Xu2026,PASS_Foundation_Yang2026},
and six-dimensional MA (6DMA) \cite{MA_Foundation_Shao2026} treat the hardware
from the communication side, and a magazine article reviews MA-enhanced secure
communication \cite{MA_Survey_Ma2026}.

Placing these bodies of work side by side does not answer the question an IoT
designer faces, namely when spatial freedom turns into security. Each study
reports a gain for one feasible set, one reconfiguration speed, and one
assumption about Eve, and these choices differ from paper to paper. A gain
reported for a continuously movable array with perfect Eve CSI therefore says
little about a switched fluid antenna that knows only Eve's channel statistics,
or about either device facing an Eve that moves or reconfigures. Several
observations also lack a common explanation. MA gains level off beyond a few
wavelengths \cite{MA_Secrecy_Cheng2024,MA_Secrecy_Tang2025}, and in a
single-antenna link extra transmit power barely raises the secrecy rate. We
add a third observation. When Eve's angle is uncertain and the uncertainty is
not calibrated, enlarging the movement region lowers the secrecy that is
actually delivered. This survey is built to explain such observations rather
than to list the studies that report them.

\begin{table*}[t]
\centering
\caption{\normalfont\scshape Related Surveys and the Question This Survey Addresses}
\label{tab:related_surveys}
\renewcommand{\arraystretch}{1.15}
\setlength{\tabcolsep}{2.5pt}
\scriptsize
\begin{tabular}{|
>{\raggedright\arraybackslash}p{3.05cm}|
>{\raggedright\arraybackslash}p{5.80cm}|
>{\raggedright\arraybackslash}p{8.55cm}|}
\hline
\cellcolor{myblue}\textbf{Survey family} &
\cellcolor{myblue}\textbf{Scope} &
\cellcolor{myblue}\textbf{What it leaves open} \\
\hline\hline
General PLS tutorials
\cite{PLS_Foundation_Shiu2011,PLS_Foundation_UdDin2018,PLS_Foundation_Mucchi2021,PLS_Foundation_Lv2024}
&
Secrecy metrics, multi-antenna and relay techniques, AN, cooperative jamming,
and multiple-access security with fixed arrays
&
Treat the legitimate and wiretap channels as given, so they cannot say how a
reconfigurable antenna changes them.
\\
\hline
IoT-oriented PLS overviews
\cite{PLS_IoT_Mukherjee2015,PLS_Framework_IoT2019}
&
Low-complexity and energy-efficient confidentiality, authentication, and key
generation for resource-constrained devices
&
Predate spatial reconfiguration, so the device-side and infrastructure-side
roles of MA, FAS, and PASS are not considered.
\\
\hline
RIS-assisted PLS surveys
\cite{RIS_Foundation_Kaur2024,RIS_Foundation_Khoshafa2025}
&
Programmable reflection in the environment with fixed transceivers
&
Control sits on a surface between the link ends. Transceiver-side movement,
port selection, and pinching, with their own timescales and CSI needs, are
outside their scope.
\\
\hline
Secure ISAC surveys \cite{ISAC_Foundation_Matsumine2025}
&
Confidentiality and covertness when sensing and communication share the
waveform
&
Study rigid apertures, not how a reconfigurable aperture changes the
target-as-eavesdropper problem or supplies adversary information.
\\
\hline
SRA tutorials and overviews
\cite{FAS_Foundation_New2025,FAS_Foundation_Hong2026,PASS_Foundation_Liu2026,PASS_Foundation_Xu2026,PASS_Foundation_Yang2026,MA_Foundation_Shao2026,MA_Survey_Ma2026}
&
Principles, channel models, hardware, and optimization of one family each,
with security as an application or, for MA, a magazine-length overview
&
Do not compare the families, and do not explain when a reported security gain
transfers to another feasible set, speed, or adversary assumption.
\\
\hline\hline
\rowcolor{gray!20}
\textbf{This survey}
&
PLS with MA, FAS, and PASS, read through a space--time--information view and
oriented to IoT constraints
&
Explains when spatial freedom yields security, supports the explanation with
simulations, reviews the security literature along the three axes, and
derives IoT design rules and open problems, including attacker-side
reconfiguration.
\\
\hline
\end{tabular}
\vspace{-0.25cm}
\end{table*}

\subsection{Contributions}
\begin{itemize}
\item We show
that MA, FAS, and PASS solve one channel-design problem over nested feasible
sets and that their security value is set by three defender--adversary
mismatches: the scale of the feasible set relative to the Bob--Eve separation
(space), the reconfiguration latency relative to channel and adversary dynamics
(time), and the knowledge each side holds about the other (information). The
view explains the observations above and turns a descriptive comparison into
design rules.
\item Position-only simulations
show that spatial freedom pays most when Eve is close to Bob, with secrecy-rate
gains over a fixed radiator of 3.6 to 8.3 times at a 0.2\,m separation, and
that transmit power cannot replace it. A calibration experiment shows that a
larger movement region amplifies the damage of uncalibrated Eve information,
so space and information are complements rather than substitutes.
\item The MA, FAS, and PASS
security studies are reviewed along the three axes, and the summary tables
record for each study the adversary information it assumes and whether it
models reconfiguration time. Read this way, the literature exposes three
recurring blind spots, namely perfect adversary CSI, instantaneous
reconfiguration, and fixed adversaries, and the same axes show that an
adversary needs capability, information, and time to exploit reconfiguration.
\item We map IoT constraints,
namely small apertures, cheap actuators, battery budgets, passive and nearby
eavesdroppers, and internal eavesdropping among co-scheduled devices, onto the
three axes, which indicates where each family fits and which problems must be
solved before SRA-based PLS can be deployed.
\end{itemize}

\subsection{Organization and Notation}
Section~\ref{sec:primer} develops the space--time--information view and its
evidence. Sections~\ref{sec:ma}--\ref{sec:pass} review MA-, FAS-, and
PASS-enabled PLS by adversary model and design approach, and each closes with
lessons stated along the three axes. Section~\ref{sec:cross_technology}
compares the families, examines their interplay with RIS, ISAC, and near-field
transmission, and proposes a reporting protocol and IoT design guidance,
Section~\ref{sec:open_challenges} discusses open problems, and
Section~\ref{sec:conclusion} concludes. Scalars are italic, vectors bold
lower-case, matrices bold upper-case, and sets calligraphic. The superscripts
$(\cdot)^{\mathsf T}$ and $(\cdot)^{H}$ denote transpose and conjugate
transpose, $\|\cdot\|$ the Euclidean norm, $\mathrm{tr}(\cdot)$ the trace, and
$\lambda$ the carrier wavelength. The operator $[x]^+$ denotes $\max\{x,0\}$,
$\Pr\{\cdot\}$ denotes probability, and $\mathbb{E}[\cdot]$ denotes
expectation. The subscripts ${\rm B}$, ${\rm E}$, ${\rm W}$, and ${\rm J}$
refer to Bob, Eve, a warden, and a jammer, respectively.

\section{Spatial Reconfiguration as Channel Design: A Space--Time--Information View}
\label{sec:primer}
This section fixes the security model, casts the three SRA families as one
channel-design problem, and develops the three axes along which the rest of
the survey reads the literature. Channel-model details are deferred to the
tutorials \cite{MA_Foundation_Shao2026,FAS_Foundation_New2025,PASS_Foundation_Liu2026}.

\subsection{Wiretap Models, Metrics, and Adversary Knowledge}
\label{sec:pls_metrics}
In the reference wiretap setting, a transmitter (Alice) sends confidential data
to Bob while Eve overhears. Let $\mathbf{s}$ denote the spatial configuration of
the SRA, and let $R_{\rm B}(\mathbf{s})$ and $R_{\rm E}(\mathbf{s})$ denote the
achievable rates of the main and wiretap links. The instantaneous secrecy rate
is defined as
\begin{equation}
R_{\rm s}(\mathbf{s})=\left[R_{\rm B}(\mathbf{s})-R_{\rm E}(\mathbf{s})\right]^+ .
\label{eq:secrecy_rate}
\end{equation}
Secrecy is a difference of rates, so an action that raises both terms equally
buys nothing, and it depends on Eve's channel, which a passive adversary has no
reason to reveal. When coding spans many fading realizations, the ergodic
secrecy rate (ESR) $\mathbb{E}[R_{\rm s}(\mathbf{s})]$ is the long-term
measure. When each codeword must carry a confidential rate $R_0$, the secrecy
outage probability (SOP) is expressed as
\begin{equation}
P_{\rm out}(R_0)=\Pr\!\left\{R_{\rm s}(\mathbf{s})<R_0\right\} .
\label{eq:sop}
\end{equation}
With several non-colluding Eves the strongest one sets the leakage, whereas
colluding Eves act as one receiver with a larger array
\cite{PLS_Foundation_Shiu2011,PLS_Foundation_UdDin2018,PLS_Foundation_Lv2024}.

In covert communication, the adversary is a warden (Willie) who decides
whether Alice is transmitting. Let $P_{\rm FA}(\mathbf{s})$ and
$P_{\rm MD}(\mathbf{s})$ denote Willie's false-alarm and missed-detection
probabilities under its optimal detector, and let
$\xi(\mathbf{s})=P_{\rm FA}(\mathbf{s})+P_{\rm MD}(\mathbf{s})$. The
covertness requirement is written as
\begin{equation}
\xi(\mathbf{s})\geq 1-\epsilon ,
\label{eq:covertness}
\end{equation}
where $\epsilon>0$ is a small tolerance. Over an additive white Gaussian noise
channel with a nonzero link to Willie and known noise statistics, at most
$O(\sqrt{n})$ covert bits fit in $n$ channel uses \cite{PLS_Foundation_Bash2013},
and positive covert rates require persistent uncertainty at Willie or an exact
spatial null \cite{PLS_Foundation_Chen2023}. An active jammer degrades Bob's
signal-to-interference-plus-noise ratio (SINR), a hybrid attacker jams Bob
while overhearing Alice, and in ISAC the sensed target may itself be Eve,
while sensing can in turn locate a potential Eve
\cite{ISAC_Foundation_Su2024_ISAC,ISAC_Foundation_Wu2025,ISAC_Foundation_Matsumine2025}.
Secret-key generation (SKG) and authentication are services that can be
requested under any of these adversaries.

Every secrecy result rests on what is assumed about Eve. We distinguish five
levels: (i) perfect instantaneous Eve CSI, (ii) imperfect or outdated CSI with
a bounded or random error, (iii) statistical CSI, (iv) location or region
information only, and (v) no Eve information, in which case the transmitter
can only strengthen Bob and spread AN elsewhere. Moving down the list turns a
secrecy-rate objective into an ergodic, outage, worst-case, or region-based
one, and the reported gain must be read accordingly.

For a fixed-position antenna (FPA) system, the PLS toolbox comprises secure
beamforming, AN placed in the null space of Bob's channel, cooperative jamming,
and relaying \cite{PLS_Foundation_UdDin2018,PLS_Foundation_Shiu2011},
decoding-order and power design against internal eavesdroppers in
non-orthogonal multiple access (NOMA) \cite{PLS_Foundation_Lv2024}, directional
modulation \cite{PLS_Foundation_Daly2009}, frequency diverse arrays (FDAs)
whose beam pattern depends on range \cite{PLS_Foundation_Lin2018}, and
key-based schemes \cite{PLS_Foundation_Yerrapragada2021,PLS_Foundation_Ara2024}.
All of them optimize waveform variables over channels that the environment and
the antenna positions have already fixed.

\subsection{One Channel-Design Problem over Nested Feasible Sets}
\label{sec:sti_problem}
Let $\mathbf{w}$ collect the waveform variables, namely precoders, AN
covariance, power, and relay or jammer weights, with feasible set
$\mathcal{W}$. An SRA adds a configuration variable $\mathbf{s}$ with feasible
set $\mathcal{S}$ that acts on the channels themselves, and the generic
SRA-enabled secrecy problem is formulated as follows:
\begin{equation}
\max_{\mathbf{s}\in\mathcal{S},\,\mathbf{w}\in\mathcal{W}}\
\left[R_{\rm B}(\mathbf{s},\mathbf{w})-R_{\rm E}(\mathbf{s},\mathbf{w})\right]^+ ,
\label{eq:generic_sra_pls}
\end{equation}
to which robustness, outage, covertness, sensing, or movement constraints may
be appended. The inner problem over $\mathbf{w}$ is the FPA problem, and the
outer problem over $\mathbf{s}$ is what SRAs add.

\begin{figure*}[t]
\centering
\includegraphics{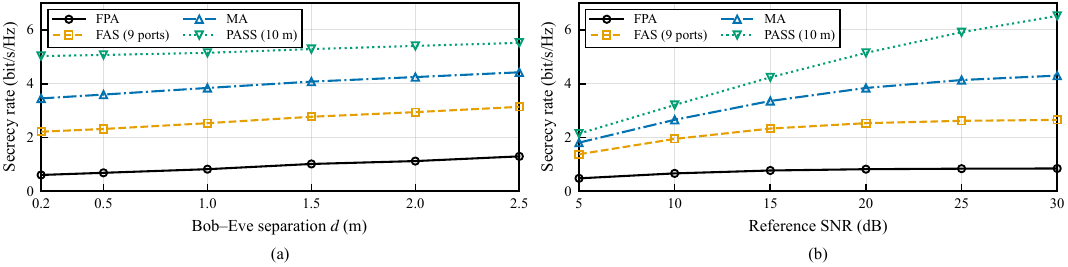}
\caption{Ergodic secrecy rate when only the radiating position changes. A
single radiating point lies on a 10\,m ceiling line 3\,m high, Bob is 7\,m along
it with Eve a further $d$, the channels are Rician with a Rician factor of 6\,dB, and no
beamformer or AN is used. The feasible positions are the ceiling center (FPA),
nine ports over $6\lambda$ (FAS), that $6\lambda$ continuously (MA), and the
whole guide with 0.2\,dB/m loss (PASS). Eve CSI is perfect and 2000
realizations are averaged. (a) SNR of 20\,dB. (b) $d=1$\,m.}
\label{fig:reconfig_gain}
\end{figure*}

The three families differ only in $\mathcal{S}$. For an MA array, $\mathbf{s}$
collects element coordinates in a movement region of a few wavelengths,
quantized by actuators and constrained by a minimum spacing, and a 6DMA adds
rotations \cite{MA_Foundation_Shao2026}. For an FAS, $\mathbf{s}$ is a vector
of port indices, each drawn from $M$ positions in a compact aperture
\cite{FAS_Foundation_Wong2021,FAS_Foundation_New2025}. For a PASS,
$\mathbf{s}$ lists pinch positions $x_m\in[0,L]$ along a waveguide of length
$L$, possibly with activation states
\cite{PASS_Foundation_Liu2026,PASS_Foundation_Xu2026,PASS_Foundation_Yang2026}.
When the three are anchored at the same reference point, as in
Fig.~\ref{fig:reconfig_gain}, their feasible sets nest. An FPA is one point, an
FAS a few ports around it, an MA the continuum between them, and a PASS the
whole guide. The ordering of their best achievable secrecy is then structural,
and what deserves study is how much each enlargement buys and what it costs.

That answer is not a property of the antenna alone. In
\cite{FAS_Secrecy_Tang2023}, Bob escapes the AN aimed at Eve simply by
switching to a port where that AN fades, a gain that exists only because Bob
and Eve observe different spatial samples and that an FAS-equipped Eve could
exploit in the same way. Three questions decide whether a configuration in
$\mathcal{S}$ helps. Is the set spatially large enough to separate Bob and Eve
(space)? Can the configuration be reached and held while it is still valid
(time)? Does the defender know enough about the adversary to choose it, and
does the adversary know enough to defeat it (information)?
Sections~\ref{sec:sti_space}--\ref{sec:sti_info} develop the three axes.

\subsection{Space: What Each Family Reshapes}
\label{sec:sti_space}
\begin{figure*}[t]
\centering
\includegraphics[width=\textwidth]{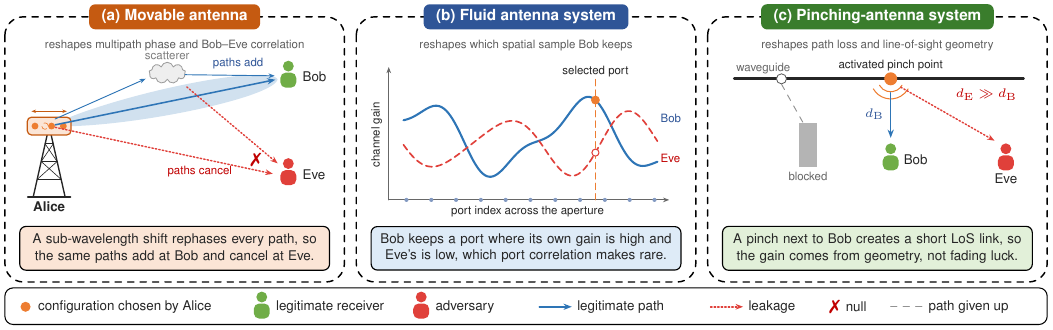}
\caption{Wiretap-channel quantity reshaped by each architecture. Movement acts
on multipath phase and therefore on Bob--Eve correlation, port selection acts on
which sample of a correlated field is retained, and pinching acts on distance
and LoS structure.}
\label{fig:shaping}
\end{figure*}

An MA element samples the multipath field at a chosen point, so a displacement
of a fraction of a wavelength changes the phase of every path. Across an
array, Bob's and Eve's steering vectors change independently, which no
precoder can achieve, and positions can be chosen so that Bob's paths add
while Eve's cancel even on a shared bearing \cite{MA_Foundation_Zhu2024,MA_Survey_Ma2026}.
The gain is a fine discrimination within a few wavelengths, and it levels off
beyond about four to six wavelengths in the far field
\cite{MA_Secrecy_Cheng2024,MA_Secrecy_Tang2025}. An FAS observes many closely
spaced ports and keeps a favorable one. Their channels are strongly
correlated, so the security resource is the effective spatial diversity of
the aperture rather than the port count, which block-correlation models make
explicit \cite{FAS_Foundation_RamirezEspinosa2024,FAS_Foundation_Wong2021}.
A fast port sequence additionally presents Eve with an effective channel it
cannot predict. A PASS acts on a different quantity. Placing a pinch near Bob
changes distance-dependent path loss and line-of-sight (LoS) availability, the
room-scale aperture makes the received phase depend on range as well as angle
\cite{PASS_Foundation_Liu2026,PASS_Foundation_Yang2026,PASS_Foundation_Ouyang2026},
and joint placement and precoding for multiple-input multiple-output (MIMO)
links confirm that placement, not only precoding, sets the rate
\cite{PASS_Foundation_Kang2025,PASS_Foundation_Xu2025}. Its costs are
in-waveguide attenuation \cite{PASS_Foundation_Xu2026_Alt} and a shared guide
that makes co-served users each other's potential eavesdroppers.
Fig.~\ref{fig:shaping} contrasts the three mechanisms.

Fig.~\ref{fig:reconfig_gain} isolates the space axis. One radiating point
serves Bob, no beamformer or AN is used, and the four systems differ only in
the feasible set from which the position is drawn. With Eve 0.2\,m from Bob,
FAS, MA, and PASS raise the secrecy rate of the FPA by factors of 3.6, 5.7,
and 8.3, and these factors fall to 2.4, 3.4, and 4.2 at 2.5\,m, where geometry
alone already separates the receivers. Raising the signal-to-noise ratio (SNR)
from 15 to 30\,dB adds only 0.07\,bit/s/Hz to the FPA, because both rates in
\eqref{eq:secrecy_rate} grow together, but 2.28\,bit/s/Hz to PASS. Two rules
follow. Spatial freedom pays most when Eve is close to Bob relative to the
resolution of the feasible set, which is the common case in dense IoT
deployments, and transmit power cannot substitute for it. The comparison
assumes perfect Eve CSI and instantaneous reconfiguration, which the other two
axes relax.

\subsection{Time: Reconfiguration Versus Channel and Adversary Dynamics}
\label{sec:sra_hardware}
A configuration protects only while it remains valid. MA elements move
mechanically, and practical stepper motors admit discrete positions and need
milliseconds to seconds per update \cite{MA_Foundation_Shao2025_Alt2},
although a prototype at 3.5 and 27.5\,GHz confirms the gains predicted by
field-response models \cite{MA_Foundation_Dong2026}. Liquid FAS designs are
similarly slow, whereas pixel and switched designs reach a new state at
electronic speed, fast enough for packet-by-packet adaptation
\cite{FAS_Foundation_Zhang2025,FAS_Foundation_Wang2025}, at the price of
insertion loss, coupling, and transients that push hardware and port selection
toward co-design \cite{FAS_Foundation_Xu2025}. PASS reconfiguration may be
mechanical, electronic, or hybrid \cite{PASS_Foundation_Xu2026}.

The reconfiguration time must be compared with four clocks. The channel
coherence time decides whether a fading-dependent configuration is still valid
when reached, the motion of Eve decides how long a null stays in place, the
observation window of a warden decides whether a state change is itself
detectable, and the adaptation rate of a jammer decides whether a receive-side
change is answered before it takes effect. Slow families therefore operate on
two timescales, with positions following geometry or statistics and
electronic precoding following fading, or they rely on prediction. Fast
switching enables state hopping and channel-based encryption, but only when
acquisition, decision, and settling fit inside the relevant interval. On an
IoT device, movement also draws energy from a small battery, which favors
switched apertures at the device and slower reconfiguration at the
infrastructure.

\subsection{Information: What Each Side Must Know}
\label{sec:sti_info}
The families differ in what they need to know about the adversary. MA and PASS
designs usually need Eve's location or channel to place a null or a focal
point, whereas FAS analysis can proceed from Eve's channel statistics because
port selection is a receiver-side decision. When nothing is known, the
defensible baseline is to move or select for Bob alone and spend residual
power on null-space AN \cite{MA_Secrecy_Cheng2025}.

Information interacts with space in a way that individual studies do not
reveal. In the calibration experiment of Section~\ref{sec:eve_csi_challenge},
enlarging an MA region from $1.5\lambda$ to $8\lambda$ lowers the
fifth-percentile secrecy rate of a design that trusts a point estimate of
Eve's angle from 3.06 to 2.45\,bit/s/Hz, but raises that of a design with
calibrated uncertainty from 3.66 to 5.46\,bit/s/Hz. A larger feasible set makes
secrecy more sensitive to the information used to choose within it, so spatial
freedom and adversary information are complements rather than substitutes.

The same axes describe the adversary. An attack through reconfiguration needs
a favorable feasible configuration, information to identify it, and time to
apply it before the defender changes again
(Section~\ref{sec:attacker_reconfiguration}). Attacker-side SRAs have been
studied for MA-equipped jammers \cite{MA_Secrecy_Maghrebi2025} and
FAS-equipped eavesdroppers and wardens
\cite{FAS_Secrecy_RostamiGhadi2024,FAS_Secrecy_Ghadi2025,FAS_Covert_Ghadi2025_Warden},
and a margin computed against a fixed adversary is an upper bound on what
survives one with equal capability. Table~\ref{tab:sra_security_comparison}
summarizes the three families along the three axes.

\begin{table*}[t]
\centering
\caption{\normalfont\scshape Space--Time--Information Comparison of the Three SRA Families}
\label{tab:sra_security_comparison}
\renewcommand{\arraystretch}{1.18}
\setlength{\tabcolsep}{2.5pt}
\scriptsize

\begin{tabular}{|
>{\raggedright\arraybackslash}p{2.60cm}|
>{\raggedright\arraybackslash}p{4.85cm}|
>{\raggedright\arraybackslash}p{4.85cm}|
>{\raggedright\arraybackslash}p{4.85cm}|}
\hline

\cellcolor{myblue}\textbf{Security-Relevant Criterion} &
\cellcolor{myblue}\textbf{Movable Antenna (MA)} &
\cellcolor{myblue}\textbf{Fluid Antenna System (FAS)} &
\cellcolor{myblue}\textbf{Pinching-Antenna System (PASS)} \\
\hline
\hline

\multicolumn{4}{|l|}{
\cellcolor{gray!15}
\textit{Space: what is controlled and at which scale}
} \\
\hline

Configuration variable
&
Continuous element coordinates, plus rotations for 6DMA, quantized by
actuators \cite{MA_Foundation_Shao2026,MA_Foundation_Shao2025_Alt2}
&
Discrete port index per element within a fixed aperture
\cite{FAS_Foundation_Wong2021,FAS_Foundation_New2025}
&
Continuous pinch positions and activation states along one or more
waveguides \cite{PASS_Foundation_Liu2026,PASS_Foundation_Xu2026}
\\
\hline

Channel quantity reshaped
&
Multipath phase, small-scale fading, and Bob--Eve spatial correlation
\cite{MA_Foundation_Zhu2024}
&
Selected spatial sample of a correlated fading field
\cite{FAS_Foundation_RamirezEspinosa2024}
&
Distance-dependent path loss, LoS availability, and near-field focal
geometry \cite{PASS_Foundation_Yang2026,PASS_Foundation_Ouyang2026}
\\
\hline

Spatial scale
&
A few wavelengths
&
A few wavelengths, in a compact terminal
&
Meters to room scale
\\
\hline
\hline

\multicolumn{4}{|l|}{
\cellcolor{gray!15}
\textit{Time: how fast and at what cost}
} \\
\hline

Reconfiguration speed versus adversary dynamics
&
Milliseconds to seconds (mechanical). Suited to slow geometry and static
adversaries \cite{MA_Foundation_Dong2026,MA_Foundation_Shao2025_Alt2}
&
Electronic switching for pixel and switched designs, slow for liquid designs.
Symbol-level operation depends on acquisition and settling times
\cite{FAS_Foundation_Zhang2025}
&
Mechanical, electronic, or hybrid control, depending on implementation
\cite{PASS_Foundation_Fan2025}
\\
\hline

Dominant impairment
&
Position error, discrete actuator steps, movement energy and wear
&
Port correlation, switching insertion loss, transients, calibration
\cite{FAS_Foundation_Xu2025}
&
In-waveguide attenuation, pinch-position error, phase calibration
\cite{PASS_Foundation_Xu2026_Alt}
\\
\hline
\hline

\multicolumn{4}{|l|}{
\cellcolor{gray!15}
\textit{Information: what must be known, and which threats fit}
} \\
\hline

Adversary knowledge typically required
&
Eve location or channel to place a null. Region-based and statistical
designs relax this need
&
Eve channel statistics suffice for outage analysis. Instantaneous Eve CSI
needed for joint port-and-beamforming design
&
Eve location to set the focal point or path-loss asymmetry. Robust designs
bound the location error
\\
\hline

Best-matched adversary models
&
Passive Eve on a bearing close to Bob, covert links, secure ISAC with
aperture shaping
&
Passive Eve under fading (outage analysis), covert and modulation-domain
schemes, cooperative jamming, key generation
&
Passive Eve at a different range, covert links, multiuser and internal
eavesdropping, secure ISAC with distributed sensing
\\
\hline

Propagation regime
&
Far field by default, near field for large apertures or hybrid-field 6DMA
\cite{MA_Foundation_Shao2026_Alt}
&
Far field by default
&
Near-field focusing when active aperture and link distances require spherical-wave modeling
\\
\hline

Attacker-side use
&
Demonstrated for an MA-equipped jammer \cite{MA_Secrecy_Maghrebi2025}
&
Studied for FAS-equipped Eves and wardens
\cite{FAS_Secrecy_RostamiGhadi2024,FAS_Covert_Ghadi2025_Warden}
&
An adversary with guide access could place its own pinches
\\
\hline

\end{tabular}
\vspace{-0.25cm}
\end{table*}

\subsection{Implications for IoT}
\label{sec:sti_iot}
IoT constraints fix where each family fits on the three axes. On the space
axis, a device offers an aperture of a few wavelengths, so device-side
protection must come from decorrelation through an FAS or a compact MA,
whereas meter-scale geometry is available only at the infrastructure, for
example through a PASS in a factory hall or a warehouse. On the time axis,
device actuators are cheap and battery powered, which favors electronic
switching at the device and slower mechanical reconfiguration at access
points (APs), unmanned aerial vehicle (UAV) platforms, and waveguides. On the
information axis, IoT eavesdroppers are passive and often unknown, so designs
that require Eve's instantaneous channel transfer least, and statistics-based
FAS designs, Bob-only MA designs, and sensing-assisted localization at the
infrastructure are the realistic starting points. The reviewed literature
already contains IoT-specific instances, including FAS-aided cooperative
jamming in uplink IoT \cite{FAS_Secrecy_Joe2026}, security-driven power
allocation for PASS-enabled IoT \cite{PASS_Secrecy_Wang2025}, PASS-assisted
covert backscatter \cite{PASS_Covert_Wang2026}, and secure UAV and low-altitude
links with MA and FAS
\cite{MA_Secrecy_Zhai2026,MA_Secrecy_Li2026,FAS_AntiJam_Guo2026}, while the
covert ISAC design for IoT in \cite{ISAC_Foundation_Xu2025} uses fixed arrays. Two IoT threats deserve particular attention
because SRAs can both relieve and aggravate them: internal eavesdropping among
co-scheduled devices, which a shared PASS waveguide makes structural, and
adversaries that are themselves cheap reconfigurable devices.

\section{Movable Antenna Systems for Physical-Layer Security}
\label{sec:ma}

An MA transceiver translates each radiating element within a region of a few
wavelengths after deployment, and a 6DMA can also rotate elements or
sub-arrays \cite{MA_Survey_Ma2026,MA_Foundation_Shao2026}. On the space axis,
an MA decorrelates Bob's and Eve's channels within a far-field aperture of a
few wavelengths even on a shared bearing, and a large movable aperture, as in
towed or distributed arrays, adds a range dimension.
Tables~\ref{tab:ma_lit_passive} and~\ref{tab:ma_lit_other} summarize the
reviewed studies.

\subsection{MA Wiretap Channel and the Canonical Secure Design Problem}
\label{sec:ma_model}
\subsubsection{Field-Response Channel}
For an MA array with $N$ elements, the configuration variable $\mathbf{s}$ of Section~\ref{sec:primer} reduces to the antenna position vector $\mathbf{t}=[\mathbf{t}_1^{\mathsf T},\ldots,\mathbf{t}_N^{\mathsf T}]^{\mathsf T}$, where $\mathbf{t}_n\in\mathcal{C}_{\rm t}$ is the coordinate of the $n$-th element in a movement region $\mathcal{C}_{\rm t}$ that is a line segment, a square, or a cube of side $A$. Almost every study reviewed here adopts the far-field \emph{field-response} model \cite{MA_Foundation_Zhu2024}, in which the channel from the array to node $u\in\{{\rm B},{\rm E},{\rm W},{\rm J}\}$ is a sum over $L_u$ paths whose complex gains $\beta_{u,l}$ do not depend on position while their phases do:
\begin{equation}
\mathbf{h}_u(\mathbf{t})
=\mathbf{F}_u(\mathbf{t})^{H}\boldsymbol{\beta}_u,\qquad
\big[\mathbf{F}_u(\mathbf{t})\big]_{l,n}
=e^{\,j\frac{2\pi}{\lambda}\boldsymbol{\rho}_{u,l}^{\mathsf T}\mathbf{t}_n},
\label{eq:ma_channel}
\end{equation}
where $\lambda$ is the wavelength, $\boldsymbol{\beta}_u=[\beta_{u,1},\ldots,\beta_{u,L_u}]^{\mathsf T}$, and $\boldsymbol{\rho}_{u,l}$ contains the direction cosines of the $l$-th path projected onto the movement coordinates, for example $\boldsymbol{\rho}_{u,l}=[\sin\theta_{u,l}\cos\phi_{u,l},\cos\theta_{u,l}]^{\mathsf T}$ for a planar region with elevation $\theta_{u,l}$ and azimuth $\phi_{u,l}$. With a single LoS path, \eqref{eq:ma_channel} reduces to a steering vector evaluated at arbitrary rather than uniform positions. When the aperture is comparable to the link distance, the planar phase is replaced by the spherical phase $2\pi\|\mathbf{t}_n-\mathbf{r}_u\|/\lambda$ to the node location $\mathbf{r}_u$, and the array then resolves range as well as angle (Section~\ref{sec:ma_beyond}).

\subsubsection{Canonical Problem}
Let $\mathbf{w}$ denote the transmit beamformer and $\mathbf{Q}\succeq\mathbf{0}$ the covariance of an AN signal, both selected by Alice after the positions are fixed. With single-antenna Bob and Eve, the SINRs at the two receivers are given by
\begin{equation}
\gamma_u(\mathbf{t},\mathbf{w},\mathbf{Q})
=\frac{|\mathbf{h}_u^{H}(\mathbf{t})\mathbf{w}|^2}
{\mathbf{h}_u^{H}(\mathbf{t})\mathbf{Q}\mathbf{h}_u(\mathbf{t})+\sigma_u^2},
\qquad u\in\{{\rm B},{\rm E}\},
\label{eq:ma_sinr}
\end{equation}
where $\sigma_u^2$ is the noise power, and the secrecy rate \eqref{eq:secrecy_rate} becomes $R_{\rm s}(\mathbf{t},\mathbf{w},\mathbf{Q})=[\log_2(1+\gamma_{\rm B})-\log_2(1+\gamma_{\rm E})]^{+}$. The canonical MA secrecy problem, the instance of \eqref{eq:generic_sra_pls} that recurs throughout this section, is expressed as
\begin{equation}
\begin{aligned}
\max_{\mathbf{t},\mathbf{w},\mathbf{Q}}\quad & R_{\rm s}(\mathbf{t},\mathbf{w},\mathbf{Q})\\
\text{s.t.}\quad & \|\mathbf{w}\|^2+\mathrm{tr}(\mathbf{Q})\le P,\quad
\mathbf{t}_n\in\mathcal{C}_{\rm t},\ \forall n,\\
& \|\mathbf{t}_n-\mathbf{t}_m\|\ge D,\ \forall n\neq m,
\end{aligned}
\label{eq:ma_problem}
\end{equation}
where $P$ is the power budget and $D$, usually $\lambda/2$, is the minimum spacing that limits mutual coupling. 
For non-colluding Eves, the largest individual leakage rate determines
secrecy. Colluding Eves require a joint-receiver model accounting for
correlation in AN and interference. Multiuser systems add per-user
rates, while covert, anti-jamming, and ISAC variants use the constraints
in Sections~\ref{sec:ma_covert}--\ref{sec:ma_isac}.

\subsubsection{What Position Controls and How It Is Optimized}
For fixed positions, \eqref{eq:ma_problem} is an FPA problem whose value
depends on the channel pair only through the gains $\|\mathbf{h}_{\rm B}\|^2$,
$\|\mathbf{h}_{\rm E}\|^2$, and the normalized correlation 
\begin{equation}
\rho_{\rm BE}(\mathbf{t})
=\frac{|\mathbf{h}_{\rm B}^{H}(\mathbf{t})\mathbf{h}_{\rm E}(\mathbf{t})|^2}
{\|\mathbf{h}_{\rm B}(\mathbf{t})\|^2\,\|\mathbf{h}_{\rm E}(\mathbf{t})\|^2}.
\label{eq:ma_corr}
\end{equation}
Under maximum-ratio transmission (MRT) with null-space AN, Eve's rate increases with
$\rho_{\rm BE}$ and decreases with the AN power that reaches Eve, which is
proportional to $1-\rho_{\rm BE}$ \cite{MA_Secrecy_Cheng2025}. 
Position optimization changes both channel gains and
\eqref{eq:ma_corr}; their relative importance is model-dependent.
In single-path far-field channels, Bob and Eve in the same direction
have proportional steering vectors, which position changes alone
cannot decorrelate. For distinct directions, null feasibility depends
on aperture, element count, spacing, and geometry. The cable-length
conditions in \cite{MA_Secrecy_Zhu2026} apply to its towed uniform linear
array (ULA) model.
Positions can also align several Eve channels within a lower-rank
subspace \cite{MA_Survey_Ma2026}.

Problem \eqref{eq:ma_problem} is nonconvex in $\mathbf{t}$ because every entry
of \eqref{eq:ma_channel} is a sum of complex exponentials of the positions.
Nearly all studies use alternating optimization (AO), also called block
coordinate descent (BCD), in which the beamforming block inherits FPA
solutions, namely the generalized eigenvector for the single-Eve
multiple-input single-output (MISO) case, semidefinite relaxation (SDR) with
successive convex approximation (SCA), and weighted minimum mean-square error
(WMMSE) reformulations. Positions are updated by projected gradient ascent
(PGA) \cite{MA_Secrecy_Hu2024,MA_Secrecy_Feng2025}, SCA or
majorization--minimization (MM) \cite{MA_Secrecy_Tang2025,MA_Secrecy_Luo2025},
Riemannian optimization \cite{MA_Secrecy_Xiong2026}, discrete sampling with
graph search or compressed sensing \cite{MA_Secrecy_Mei2024,MA_Secrecy_Li2026_RIS},
or population and learning-based search such as particle swarm optimization
(PSO), simulated annealing (SA), deep reinforcement learning (DRL), and
transformer predictors
\cite{MA_Secrecy_Ding2025,MA_Covert_Xie2025,MA_Secrecy_Wang2026_Alt}. Gradient
methods reach local optima within tens of iterations, so multi-start
initialization is common \cite{MA_Secrecy_Lou2026}, whereas population methods
are two to three orders of magnitude slower \cite{MA_Secrecy_Wang2026_Alt}. On
the time axis, movement is slow compared with fading, so positions follow
long-term statistics while $\mathbf{w}$ and $\mathbf{Q}$ follow instantaneous
CSI (Section~\ref{sec:ma_robust}).
\begin{figure*}[t]
\centering
\begin{subfigure}[t]{0.47\textwidth}
\centering
\includegraphics[width=\linewidth]{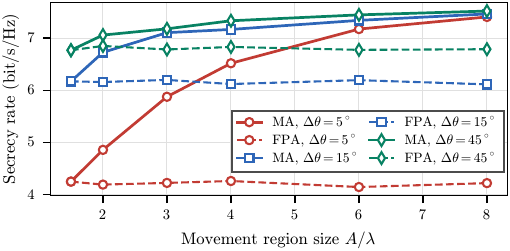}
\caption{Effect of the movement region size.}
\label{fig:ma_example_a}
\end{subfigure}
\hfill
\begin{subfigure}[t]{0.47\textwidth}
\centering
\includegraphics[width=\linewidth]{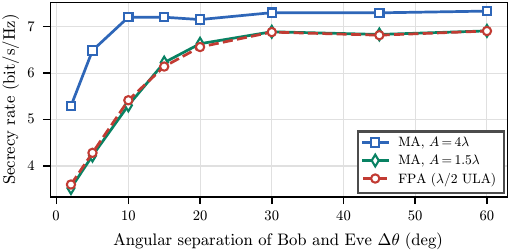}
\caption{Effect of the Bob--Eve angular separation.}
\label{fig:ma_example_b}
\end{subfigure}
\caption{Illustrative example of \eqref{eq:ma_problem} without AN. Alice has $N=4$ antennas on a segment of length $A$ with spacing $D=\lambda/2$, Bob is at broadside, and Eve is at an angular offset $\Delta\theta$. Each channel has one LoS and four non-LoS paths with a Rician factor of 10\,dB, and the transmit SNR is 15\,dB. The optimal MISO secrecy beamformer is used, positions are found by multi-start coordinate search, and curves are averaged over 200 realizations. The FPA benchmark is a $\lambda/2$-spaced ULA, which coincides with the MA system at $A=1.5\lambda$.}
\label{fig:ma_example}
\end{figure*}

\subsubsection{Illustrative Example}
Fig.~\ref{fig:ma_example} quantifies the two rules above in the simplest setting. In Fig.~\ref{fig:ma_example}(\subref{fig:ma_example_a}), the FPA secrecy rate is independent of the region because the array cannot use it, whereas the MA rate grows with $A$ and levels off beyond four to six wavelengths, as reported in \cite{MA_Secrecy_Cheng2024,MA_Secrecy_Tang2025}. The gain depends strongly on the geometry. With Eve only $5^\circ$ from Bob, the rate rises from 4.25\,bit/s/Hz for the ULA to 7.41\,bit/s/Hz at $A=8\lambda$, a 74\% improvement, whereas at $\Delta\theta=45^\circ$, the improvement is 11\% because the ULA already separates the two receivers. Fig.~\ref{fig:ma_example}(\subref{fig:ma_example_b}) shows the same fact from the other side. 
With $A=4\lambda$, the MA rate is nearly flat for
$\Delta\theta\ge10^\circ$, providing secrecy performance at
$10^\circ$ comparable to the ULA at approximately $30^\circ$.
Perfect Eve CSI and neglected movement time make this an idealized
benchmark for the considered geometry.

\subsection{Securing Against Passive Eavesdroppers}
\label{sec:ma_passive}
\subsubsection{Canonical Joint Position and Beamforming Designs}
\label{sec:ma_canonical}
Two studies fixed the template. In \cite{MA_Secrecy_Hu2024}, a linear MA
array facing colluding Eves over LoS channels combines a closed-form
generalized-eigenvector beamformer with PGA position updates, and $N=3$
elements null two Eves while keeping Bob's gain. In \cite{MA_Secrecy_Cheng2024},
elements move in a planar region under \eqref{eq:ma_channel}, and at 5\,dB and
$A=4\lambda$ the secrecy rate exceeds that of a ULA by 65.7\% and that of
antenna selection over a $2N$-element ULA by 22.6\%. Discrete sampling
\cite{MA_Secrecy_Mei2024} turns the search into a graph path problem that
partial enumeration solves optimally with about 36 points over $6\lambda$.

The template was then extended in three directions. For a MIMO link with a
multi-antenna Eve and general AN, WMMSE and MM designs raise the secrecy rate
from 3.22 to 10.19\,bit/s/Hz as the MAs grow from 4 to 16, while a 0.2\,rad
departure-angle error costs 21\% \cite{MA_Secrecy_Tang2025}. With a single
radio-frequency (RF) chain and constant-modulus phase shifters, the multicast
secrecy problem is NP-hard, but a product-manifold solution approaches the
fully digital rate \cite{MA_Secrecy_Xiong2026}. With multiple users and
cooperating Eves, fractional programming (FP) shows that the sum secrecy rate
becomes non-monotonic in the SNR once the Eves outnumber the users
\cite{MA_Secrecy_Cheng2026}.

AN interacts with movement in a specific way. Against many non-colluding
Eves, movement alone equalizes the leakage only while the Eves are fewer than
the elements, and AN provides most of the gain beyond that or at high power
\cite{MA_Secrecy_Luo2025}. Keeping an FPA sub-array for the signal and moving
a sub-array that generates AN, so that the AN pattern follows moving Eves,
gains 42\% over FPA-generated AN and 9\% over an all-movable array
\cite{MA_Secrecy_Yu2025}, and rotating 6DMA surfaces outperforms partially
movable arrays against cooperating Eves \cite{MA_Secrecy_Qian2026}.

\subsubsection{Robustness to Imperfect, Statistical, or Absent Eve CSI}
\label{sec:ma_robust}
A silent Eve reveals no instantaneous CSI, so the credibility of the designs above rests on how the CSI levels (\textit{ii})--(\textit{v}) of Section~\ref{sec:pls_metrics} are handled. Level~(\textit{iii}), statistical CSI, was addressed first. In \cite{MA_Secrecy_Hu2024_NoCSI}, the Eves' channels are Rician with a known LoS component, the SOP is obtained in closed form through a Gamma approximation, zero-forcing (ZF) achieves zero outage as the Rician factor grows if $N$ exceeds the number of Eves, and an FPA needs four additional antennas to match the MA outage. Level~(\textit{v}), no Eve information at all, is handled in \cite{MA_Secrecy_Cheng2025} by moving the elements to maximize Bob's channel gain, meeting Bob's SNR target with minimum power, and spending the remainder as null-space AN, with a closed-form secrecy rate that depends on Eve only through \eqref{eq:ma_corr} and saturates for $A>4\lambda$.

Level~(\textit{iv}), location or region information, dominates the aerial and low-altitude studies. In \cite{MA_Secrecy_Feng2025}, an Eve of unknown position is represented by a virtual MA array of candidate locations, the design maximizes the minimum secrecy rate over users against the best candidate, and with Bob CSI alone the MA still outperforms the FPA whereas with no CSI it does not. Bounded circular Eve regions are handled by a triangle-inequality bound in \cite{MA_Secrecy_Zhai2026}, a 50\,m location uncertainty is treated as a worst case in \cite{MA_Secrecy_Kim2026}, and the equivalence model of \cite{MA_Secrecy_Zhao2025} replaces several FPA Eves at uncertain positions by one virtual Eve equipped with an MA array. Level~(\textit{ii}), bounded CSI error, appears in the directional-modulation design of \cite{MA_Secrecy_Li2026_RIS} and in the ISAC design of \cite{MA_SecureISAC_LeHung2025}, and \cite{MA_Secrecy_Ding2025} reports that errors in the departure angles cost up to 18\% of the sum secrecy rate while errors in the arrival angles are almost harmless.

Prediction is the third response. Because a stepper motor needs milliseconds to seconds per update \cite{MA_Foundation_Shao2025_Alt2}, a position optimized for the current channel may be reached after the channel and Eve have moved. The transformer of \cite{MA_Secrecy_Wang2026_Alt} forecasts the next positions from the histories of Bob's and Eve's channels with a loss that prioritizes secrecy over geometric accuracy, raises the average secrecy rate (ASR) by 48\% over a generic transformer in a 3rd Generation Partnership Project (3GPP) vehicular scenario, and infers in 7\,ms against 3.6\,s for online PSO. Prediction uncertainty must therefore be included in the security constraints.

\subsubsection{Network-Level Extensions: Multiuser, Cooperative, Full-Duplex, and Wireless-Powered Systems}
\label{sec:ma_network}
Multiuser designs add interference and resource-sharing decisions to movement. In MA-assisted NOMA with colluding Eves, \cite{MA_Secrecy_Lou2026} finds that movement alone beats AN alone while active beamforming with power allocation contributes more than movement. Physical-layer service integration turns a served user into an internal eavesdropper, and \cite{MA_Secrecy_Shen2025} shows that MAs enlarge the achievable secrecy--multicast rate region. In the two-hop relay network of \cite{MA_Secrecy_Shang2026}, a multi-antenna Bob emits ZF jamming toward colluding Eves during the first hop, and joint position and beamforming design improves the secrecy rate by up to 70\% over an FPA source.

Full-duplex (FD) base stations (BSs) couple transmit and receive positions. With
movable transmit and receive arrays and AN against colluding Eves,
receive-side movement lowers the self-interference channel by more than
20\,dB and the sum secrecy rate saturates near $5\lambda$, whereas without AN
the FD system falls to half-duplex performance when the Eves are numerous
\cite{MA_Secrecy_Ding2025}. In simultaneous wireless information and power
transfer (SWIPT), MAs gain 44--47\% in harvested power under leakage
constraints \cite{MA_Secrecy_Dong2025}, which matters for wirelessly powered
IoT nodes. Movement must therefore be optimized jointly with the scheduling,
power, and duplexing decisions of the protocol.

\subsubsection{Beyond Far-Field Spatial Beamforming: Near-Field and Waveform-Domain Designs}
\label{sec:ma_beyond}
In a single-path far-field model, position control alone cannot separate
Bob and Eve on the same bearing, and near-field or frequency-dependent designs
add range sensitivity. With 64 to 140 MAs in a region of up to $100\lambda$ and
an Eve on the user's bearing but closer to the array, joint hybrid-beamformer
and position design on a Fresnel surrogate raises the secrecy rate from 1.04
to 10.29\,bit/s/Hz, whereas a far-field design yields almost zero
\cite{MA_Secrecy_Ma2025}, and a smaller near-field study reports 15--18\%
gains \cite{MA_Secrecy_Wang2026}. Towed MA arrays carry sub-arrays on
drone-pulled cables, so the aperture spans meters, and the Bob--Eve
correlation of a towed ULA vanishes once the cable length times the angular
separation exceeds $\lambda$ \cite{MA_Secrecy_Zhu2026}. Near-field SRA security
is revisited in Section~\ref{sec:nearfield_pls}.

The second family adds a frequency or symbol-level variable. Movable FDAs
decorrelate Bob and Eve in angle and range by block successive upper-bound
minimization (BSUM) and PGA, for example with Bob at $30^\circ$ and Eve at
$32^\circ$, although the secrecy rate is zero if the two angles coincide
\cite{MA_Secrecy_Wu2025}, and they can form a dot-shaped pattern that peaks at
Bob and is minimal at several Eves \cite{PLS_Foundation_Zhao2025}. Directional
modulation (DM) with 24 MAs keeps the constellation intact at Bob's bearing
with sidelobes below $-10$\,dB across an eavesdropping sector
\cite{MA_Secrecy_Li2025_Alt}, and an RIS-aided DM design lets 24 MAs match 40
FPAs \cite{MA_Secrecy_Li2026_RIS}. These gains presuppose frequency
synchronization and an Eve that does not know the signaling structure, which
the studies do not test.

\subsubsection{Aerial and Mobile Platforms}
\label{sec:ma_aerial}
Aerial platforms combine the macro-mobility of the vehicle with the
micro-mobility of its elements, which suits low-altitude IoT. A UAV with five
MAs on a $5\lambda$ track facing Eves in uncertain circular regions serves about
20\% more users than an FPA UAV at 3.5\,bit/s/Hz with more than 40\% less power
\cite{MA_Secrecy_Zhai2026}, and a UAV friendly jammer with a rotatable MA panel
gains about 40\% in secrecy energy efficiency (SEE) because the panel lets it take a
shorter path \cite{MA_Secrecy_Kim2026}. Covert UAV links with MA arrays are
treated in \cite{MA_Covert_Mao2025_UAV}. Comparing a hovering UAV with a
$4\lambda$ MA array against a flying UAV with a fixed ULA,
\cite{MA_Secrecy_Li2026} finds that movement wins at low power or with few
antennas because it costs almost no energy, whereas trajectory wins at higher
power and with larger arrays because it changes distance and blockage, an
instance of the space axis acting at two scales.
\subsection{Covert Communications with MAs}
\label{sec:ma_covert}

Covert design replaces Eve by the warden Willie, who tests whether Alice is transmitting, and the constraint \eqref{eq:covertness} on the detection error probability (DEP) replaces the secrecy rate. 
For an energy detector in the long-observation limit, suppose Willie's
noise power is log-uniform over
$[\sigma_{\rm W}^2/\varrho,\varrho\sigma_{\rm W}^2]$, with
$\varrho>1$. The minimum DEP over thresholds is expressed as
\cite{MA_Covert_Liu2025,MA_Covert_Wang2025}
\begin{equation}
\xi^{\star}(\mathbf{t},\mathbf{w})
=\bigg[1-\frac{\ln\!\big(1+\varrho
|\mathbf{h}_{\rm W}^{H}(\mathbf{t})\mathbf{w}|^2/\sigma_{\rm W}^2\big)}
{2\ln\varrho}\bigg]^+ .
\label{eq:ma_dep}
\end{equation}
For $0<\epsilon<1$, $\xi^{\star}\ge1-\epsilon$ is equivalent to
$|\mathbf{h}_{\rm W}^{H}(\mathbf{t})\mathbf{w}|^2\le\eta(\epsilon,\varrho)$,
where $\eta(\epsilon,\varrho)
=\sigma_{\rm W}^2(\varrho^{2\epsilon}-1)/\varrho$.
The covert problem maximizes Bob's rate under this leakage cap and
the constraints in \eqref{eq:ma_problem}. With known noise power,
a Kullback--Leibler (KL) divergence bound gives a quadratic leakage constraint
\cite{MA_Covert_Xie2025}. Positions affect covertness through
$\mathbf{h}_{\rm W}(\mathbf{t})$, with gains depending on the
Bob--Willie geometry.

The first designs are single-slot MISO. With several single-antenna wardens
at known angles, a linear array nulls all wardens with fewer elements than a
ULA, although the advantage shrinks as $N$ grows \cite{MA_Covert_Liu2025}.
Under the multipath model with Willie 1\,m from Bob, a one-wavelength
displacement changes the received power by 16\,dB, and a two-element MA array
doubles the covert rate of its FPA counterpart with two paths
\cite{MA_Covert_Wang2025}. The multiuser sum covert rate is maximized by BSUM
in \cite{MA_Covert_Mao2025}. With an RIS creating the blocked direct link and a
deep Q-network (DQN) planning the MA trajectory over several slots, the covert
rate exceeds that of an FPA by 12.6\% and two MAs beat four FPAs
\cite{MA_Covert_Xie2025}. In the FD design of \cite{MAFAS_Covert_Jia2026},
described with both fluid-antenna and MA terminology, Bob jams with random
power so that Willie's uncertainty comes from the jammer, and the optimized
positions differ from those that maximize Bob's gain because those would also
raise Willie's. UAV-mounted covert MA links \cite{MA_Covert_Mao2025_UAV} and
covert dual-functional radar-communication (DFRC) with colluding wardens
\cite{MA_Covert_Yang2026} complete the picture.

Three caveats apply, all on the time and information axes. Every study
assumes Willie's channel or angle to be known at Alice, although a warden never
transmits. The gains are largest at low power with few antennas and paths,
where FPA beamforming is weakest. A position optimized against an energy
detector need not remain covert against a multi-antenna or location-adaptive
warden.

\subsection{Anti-Jamming and Combined Attacks}
\label{sec:ma_antijam}
An active jammer transmits, so the relevant channel is the one from the jammer
to Bob, and the natural place for movement is Bob's receive array. With
receive positions $\mathbf{r}$, combiner $\mathbf{v}$, and $J$ jammers of
powers $P_j$, the output SINR is given by
\begin{equation}
\gamma_{\rm B}(\mathbf{r},\mathbf{v})
=\frac{P\,|\mathbf{v}^{H}\mathbf{h}_{\rm B}(\mathbf{r})|^2}
{\mathbf{v}^{H}\Big(\sum_{j=1}^{J}P_j\mathbf{h}_j(\mathbf{r})\mathbf{h}_j^{H}(\mathbf{r})+\sigma_{\rm B}^2\mathbf{I}\Big)\mathbf{v}},
\label{eq:ma_jam}
\end{equation}
whose maximizer over $\mathbf{v}$ is the minimum-variance
distortionless-response (MVDR) combiner, so that the design reduces to
choosing $\mathbf{r}$ to decorrelate $\mathbf{h}_{\rm B}$ from the jamming
channels, the receive-side mirror image of \eqref{eq:ma_corr}. The
deep-learning framework of \cite{MA_AntiJam_Tang2025} trains a multilayer
perceptron to output the positions and reaches near-optimal mitigation at
negligible online cost, with a deep-unfolding counterpart in
\cite{MA_AntiJam_Zhang2026}. The practical difficulty is that the jamming
covariance in \eqref{eq:ma_jam} is unknown and changes with the positions. The
framework of \cite{MA_AntiJam_Chen2026} replaces it by the sample covariance
measured at the current position anchor, proves that this surrogate is locally
accurate while a historically averaged one carries a non-vanishing geometric
bias, and adapts the MVDR weights per snapshot and the positions per block.

A hybrid attacker jams Bob while Eves overhear Alice, and
\cite{MA_Secrecy_Zhai2026_Alt} is the only reviewed design that models both at
once. The BS and each user carry MAs, the jammer's beamformer is
bounded by a Cauchy--Schwarz worst case, and the minimum secrecy rate over
user--Eve pairs is maximized by BCD with Taylor surrogates. The result assigns
roles. Transmit-side movement mainly reduces leakage, since it shapes Bob's and
Eve's channels together, whereas receive-side movement mainly counters
jamming, since it changes only the user's SINR. Movement is equally available
to the attacker. An MA-equipped jammer reduces the sum rate of a multiuser
downlink 30\% more effectively and raises the outage probability 25\% more
than an FPA jammer \cite{MA_Secrecy_Maghrebi2025}, and an MA-enabled
legitimate jammer that must subvert a suspicious transmitter that adapts its
power allocation \cite{MA_AntiJam_Hu2026} is at once a proactive-monitoring
tool and a demonstration of the attacker's capability. Because the jammer
adapts, the appropriate objective is a worst-case or game-theoretic utility,
and the few genuine MA anti-jamming studies still leave external jammers,
untrusted FD nodes, and pilot contamination to be distinguished.
\renewcommand{\dbltopfraction}{0.95}\renewcommand{\dblfloatpagefraction}{0.6}
\begin{table*}[!t]
\centering
\caption{\normalfont\scshape Summary of MA-Enabled PLS Studies Against Passive Eavesdroppers (Section~\ref{sec:ma_passive})}
\label{tab:ma_lit_passive}
\renewcommand{\arraystretch}{1.0}
\setlength{\tabcolsep}{2.0pt}
\fontsize{6.5}{7.6}\selectfont
\begin{tabular}{|
>{\raggedright\arraybackslash}p{0.95cm}|
>{\raggedright\arraybackslash}p{4.45cm}|
>{\raggedright\arraybackslash}p{1.65cm}|
>{\centering\arraybackslash}p{0.52cm}|
>{\raggedright\arraybackslash}p{3.65cm}|
>{\raggedright\arraybackslash}p{5.91cm}|}
\hline
\cellcolor{myblue}\textbf{Ref.} &
\cellcolor{myblue}\textbf{Scenario (MA side; channel; adversary)} &
\cellcolor{myblue}\textbf{Eve knowledge} &
\cellcolor{myblue}\textbf{Time} &
\cellcolor{myblue}\textbf{Metric / method} &
\cellcolor{myblue}\textbf{Principal finding} \\
\hline\hline
\multicolumn{6}{|l|}{\cellcolor{gray!15}\textit{Canonical joint position and beamforming designs (Sec.~\ref{sec:ma_canonical})}} \\
\hline
\cite{MA_Secrecy_Hu2024} & Tx MAs, 1-D, LoS; colluding Eves & Perfect & N & Secrecy rate / gen.\ eigenvector, PGA & $N=3$ MAs null two Eves while keeping Bob's gain \\
\hline
\cite{MA_Secrecy_Cheng2024} & Tx MAs, 2-D, multipath; single Eve & Perfect & N & Secrecy rate, power / closed-form eigenvalue, gradient & +65.7\% over ULA and +22.6\% over antenna selection at 5\,dB, $A=4\lambda$ \\
\hline
\cite{MA_Secrecy_Mei2024} & Tx MAs, discretized 1-D; single Eve & Perfect & N & Secrecy rate / graph search & Globally optimal enumeration; 36 points over $6\lambda$ suffice \\
\hline
\cite{MA_Secrecy_Tang2025} & Tx MAs, 2-D, MIMO with multi-antenna Eve, AN & Perfect (errors swept) & N & Secrecy rate / WMMSE, MM & 3.22$\to$10.19\,bit/s/Hz for 4$\to$16 MAs; 0.2\,rad AoD error costs 21\% \\
\hline
\cite{MA_Secrecy_Xiong2026} & Tx MAs, 1-D, analog constant-modulus beamforming; multicast, non-colluding Eves & Perfect & N & Multicast secrecy rate / product-manifold CG & NP-hard; close to fully digital MA; lowest Bob--Eve correlation \\
\hline
\cite{MA_Secrecy_Cheng2026} & Tx MAs, 2-D, multiuser; cooperating Eves & Perfect & N & Sum secrecy rate / FP, BCD & Sum secrecy rate non-monotonic in SNR when Eves outnumber users \\
\hline
\cite{MA_Secrecy_Luo2025} & Tx MAs, 1-D, LoS, AN; many non-colluding Eves & Perfect & N & Min.\ secrecy rate / SDR, SCA & Movement suffices while Eves $<N$; AN dominates beyond \\
\hline
\cite{MA_Secrecy_Yu2025} & Hybrid FPA (signal) + MA sub-array (AN); mobile colluding Eves & Perfect & P & Average secrecy rate / Nesterov PGA & +42\% over FPA-generated AN, +9\% over all-MA \\
\hline
\cite{MA_Secrecy_Qian2026} & 6DMA surfaces with AN; cooperating Eves & Perfect & N & Sum secrecy rate / AO, BCD & Rotation beats partially movable and FPA systems \\
\hline
\multicolumn{6}{|l|}{\cellcolor{gray!15}\textit{Robustness to imperfect, statistical, or absent Eve CSI (Sec.~\ref{sec:ma_robust})}} \\
\hline
\cite{MA_Secrecy_Hu2024_NoCSI} & Tx MAs, 1-D; colluding Rician Eves & Statistical & N & SOP (closed form) / alternating PGA, ZF & ZF gives zero outage if $N>$ \#Eves at high Rician factor; FPA needs 4 more antennas \\
\hline
\cite{MA_Secrecy_Cheng2025} & Tx MAs, 2-D, null-space AN; hidden Eve & None & N & Secrecy rate / MRT, gradient & Closed-form rate in $\rho_{\rm BE}$; saturates for $A>4\lambda$ \\
\hline
\cite{MA_Secrecy_Feng2025} & Tx MAs, multiuser; Eve of unknown position & Location region & N & Max--min secrecy rate / SA, PGA & Virtual-MA Eve model; moving a subset of elements can beat moving all \\
\hline
\cite{MA_Secrecy_Zhao2025} & Low-altitude; multiple uncertain Eves & Location region & N & Secrecy rate (closed form) / equivalence model & Several FPA Eves $\equiv$ one virtual MA-equipped Eve \\
\hline
\cite{MA_Secrecy_Wang2026_Alt} & Tx MAs, vehicular; mobile Eve (3GPP) & Historical CSI & Y & Average secrecy rate, SPSC / transformer & +48\% over generic transformer; 7\,ms inference vs 3.6\,s PSO \\
\hline
\multicolumn{6}{|l|}{\cellcolor{gray!15}\textit{Network-level extensions (Sec.~\ref{sec:ma_network})}} \\
\hline
\cite{MA_Secrecy_Lou2026} & NOMA downlink; colluding Eves & Perfect & N & Sum secrecy rate / SDR, multi-start gradient & MA $>$ AN alone; beamforming with power allocation contributes more \\
\hline
\cite{MA_Secrecy_Shen2025} & PHY-SI: multicast + confidential; internal Eve & Perfect & N & Secrecy rate under multicast rate / SDR, sampling & MA enlarges the secrecy--multicast rate region \\
\hline
\cite{MA_Secrecy_Shang2026} & Relay, Bob ZF jamming; colluding Eves & Perfect & N & Secrecy rate / gen.\ eigenvector, PGA & Up to 70\% over FPA source \\
\hline
\cite{MA_Secrecy_Ding2025} & FD base station with Tx and Rx MAs, AN; colluding Eves & Perfect (errors swept) & N & Sum secrecy rate (UL+DL) / SCA, SDR, PSO & Rx movement cuts self-interference $>20$\,dB; saturates at $5\lambda$ \\
\hline
\cite{MA_Secrecy_Dong2025} & SWIPT, AN; single Eve & Perfect & N & Harvested energy under leakage cap / BCD, SCA & +44--47\% harvested power over FPA \\
\hline
\multicolumn{6}{|l|}{\cellcolor{gray!15}\textit{Near-field and waveform-domain designs (Sec.~\ref{sec:ma_beyond})}} \\
\hline
\cite{MA_Secrecy_Ma2025,MA_Secrecy_Wang2026} & Near-field MIMO/MISO, region up to $100\lambda$; Eve on Bob's bearing & Perfect & N & Secrecy rate / WMMSE, manifold, MM & 1.04$\to$10.29\,bit/s/Hz; far-field design $\approx0$; region matters more than power \\
\hline
\cite{MA_Secrecy_Zhu2026} & Towed MA sub-arrays on drone cables (meters); multiple Eves & Statistical locations & N & Ergodic rate under ZF / Riemannian CG & Near MRT bound; correlation vanishes once cable length $\times$ angular gap $\ge\lambda$ \\
\hline
\cite{MA_Secrecy_Wu2025,PLS_Foundation_Zhao2025} & Movable FDA, LoS; Eve $2^\circ$ from Bob or aligned; colluding Eves & Perfect & N & Secrecy rate / BSUM, PGA & Positions give angular nulls, offsets give range nulls; zero if angles coincide \\
\hline
\cite{MA_Secrecy_Li2025_Alt,MA_Secrecy_Li2026_RIS} & Directional modulation; 24 MAs / discrete candidates with AN and active RIS & Angular sector / bounded error & N & Pattern, BER, secrecy rate / SA, compressed sensing & Sidelobes $<-10$\,dB in Eve sector; 24 MAs match 40 FPAs \\
\hline
\multicolumn{6}{|l|}{\cellcolor{gray!15}\textit{Aerial and mobile platforms (Sec.~\ref{sec:ma_aerial})}} \\
\hline
\cite{MA_Secrecy_Zhai2026} & UAV with 1-D MAs, time-division users; Eves in circular regions & Location region & P & Min.\ time-averaged secrecy rate / BCD, SCA & 20\% more users at 3.5\,bit/s/Hz with $>40$\% less power \\
\hline
\cite{MA_Secrecy_Kim2026} & UAV friendly jammer with rotatable MA panel & Location region & P & Secrecy energy efficiency / SCA, Dinkelbach, PGA & $\approx$40\% higher SEE than fixed panel \\
\hline
\cite{MA_Secrecy_Li2026} & Hovering UAV with MAs vs flying UAV with ULA & Perfect & P & Average secrecy rate / SA, PGA, SCA & MA wins at low power or few antennas; trajectory wins at high power \\
\hline
\multicolumn{6}{|>{\raggedright\arraybackslash}p{17.32cm}|}{AoD: angle of departure; BER: bit-error rate; CG: conjugate gradient; PHY-SI: physical-layer service integration; SPSC: strictly positive secrecy capacity probability; Tx/Rx: transmit/receive; UL/DL: uplink/downlink. Time: Y, antenna reconfiguration time modeled (movement, switching, or decision delay, per-slot movement limits, or two-timescale updates); P, only platform or adversary dynamics modeled; N, instantaneous snapshot.} \\
\hline
\end{tabular}
\vspace{-0.25cm}
\end{table*}

\subsection{Secure ISAC with MAs}
\label{sec:ma_isac}
In ISAC, the transmitter must deliver enough energy toward a target to sense
it while keeping the confidential stream undecodable, and the target may itself
be Eve. With sensing covariance $\mathbf{R}_{\rm r}$ and the steering vector
$\mathbf{a}(\theta_{\rm T},\mathbf{t})$ of \eqref{eq:ma_channel} toward the
target direction $\theta_{\rm T}$, the transmit beampattern gain of
\begin{equation}
G(\theta_{\rm T},\mathbf{t})
=\mathbf{a}^{H}(\theta_{\rm T},\mathbf{t})\big(\mathbf{w}\mathbf{w}^{H}+\mathbf{R}_{\rm r}\big)\mathbf{a}(\theta_{\rm T},\mathbf{t})
\label{eq:ma_isac}
\end{equation}
is the quantity a sensing constraint lower-bounds, while
$|\mathbf{a}^{H}(\theta_{\rm T},\mathbf{t})\mathbf{w}|^2$ is the leakage when
the target is a LoS Eve. The two share the steering vector, so the conflict is
structural, and the designer can only move its resolution into
$\mathbf{R}_{\rm r}$, which serves as AN at the target, and into the positions
$\mathbf{t}$, which decide how different $\mathbf{a}(\theta_{\rm T},\mathbf{t})$
is from Bob's channel.

The designs differ in where the MAs sit and how sensing is measured. In an
RIS-assisted network, joint position and beamforming design improves secrecy
over the FPA, while a tighter beampattern requirement at the eavesdropping
target reduces it \cite{MA_SecureISAC_Cao2026}. With MAs at the users and a
radar-SNR floor, the gain over an FPA is about 30\% and saturates above
$3.5\lambda$ \cite{MA_SecureISAC_Ma2025}, a simultaneously transmitting and
reflecting RIS (STAR-RIS) extends the max--min secrecy rate to both half-spaces
\cite{MA_SecureISAC_Chen2025}, and a closed-form SCA over positions under a
four-direction beampattern constraint gains 55\% \cite{MA_SecureISAC_Nguyen2025}.
Learning handles mixed action spaces, for example a dueling double DQN for
discrete positions with a policy-gradient agent for the beamformers under a
Cram\'er--Rao bound (CRB) constraint \cite{MA_SecureISAC_Bian2026}, and
proximal policy optimization under bounded Eve CSI error, where four MAs match
eight FPAs and raising the sensing threshold from 5 to 20\,dB costs 9\% of the
worst-case secrecy rate against 27\% with FPAs \cite{MA_SecureISAC_LeHung2025}.
On the information axis, the sensing-assisted design of
\cite{MA_SecureISAC_Chen2026_Sensing} derives a closed-form CRB showing how
positions control the uncertainty of Eve's parameters and then designs
against it, so that sensing supplies the adversary information rather than
assuming it. Covert DFRC \cite{MA_Covert_Yang2026} and dual-scale beams that
sense wide before serving narrow \cite{MA_Secrecy_Sun2026} complete the set.
A convincing secure-ISAC design must state whether the target is Eve, whether
its location is inferred from echoes or assumed, and whether the sensing
waveform carries confidential symbols.
\begin{table*}[t]
\centering
\caption{\normalfont\scshape Summary of MA-Enabled PLS Studies Against Wardens, Jammers, and ISAC Adversaries (Sections~\ref{sec:ma_covert}--\ref{sec:ma_isac})}
\label{tab:ma_lit_other}
\renewcommand{\arraystretch}{1.0}
\setlength{\tabcolsep}{2.0pt}
\fontsize{6.5}{7.6}\selectfont
\begin{tabular}{|
>{\raggedright\arraybackslash}p{0.95cm}|
>{\raggedright\arraybackslash}p{4.45cm}|
>{\raggedright\arraybackslash}p{1.65cm}|
>{\centering\arraybackslash}p{0.52cm}|
>{\raggedright\arraybackslash}p{3.65cm}|
>{\raggedright\arraybackslash}p{5.91cm}|}
\hline
\cellcolor{myblue}\textbf{Ref.} &
\cellcolor{myblue}\textbf{Scenario (MA side; channel; adversary)} &
\cellcolor{myblue}\textbf{Adversary knowledge} &
\cellcolor{myblue}\textbf{Time} &
\cellcolor{myblue}\textbf{Metric / method} &
\cellcolor{myblue}\textbf{Principal finding} \\
\hline\hline
\multicolumn{6}{|l|}{\cellcolor{gray!15}\textit{Covert communications (Sec.~\ref{sec:ma_covert})}} \\
\hline
\cite{MA_Covert_Liu2025} & Tx MAs, 1-D, LoS; several wardens, noise uncertainty & Warden angles & N & Covert rate under DEP / SCA & Nulls all wardens with fewer elements; gain shrinks with $N$ \\
\hline
\cite{MA_Covert_Wang2025} & Tx MAs, 2-D, multipath; warden 1\,m from Bob & Warden channel & N & Covert rate under DEP / SDP, MM & 16\,dB change per wavelength; 100\% gain for $N=2$, two paths \\
\hline
\cite{MA_Covert_Mao2025} & Tx MAs, multiuser; general noise uncertainty & Warden channel & N & Sum covert rate under DEP / BSUM & Position optimization raises the covert sum rate \\
\hline
\cite{MA_Covert_Xie2025} & Tx MAs, RIS link, multi-slot trajectory & Cascaded warden channel & Y & Sum covert rate (KL bound) / SDR, DQN & +12.6\% over FPA; 2 MAs beat 4 FPAs \\
\hline
\cite{MAFAS_Covert_Jia2026} & Tx MAs/FAs, MIMO; FD Bob with random-power jamming; multi-antenna warden & Perfect (all links) & N & Expected covert rate / FP, PDD, SCA & Covertness $\equiv$ leakage-to-jamming ratio; $>9$\% over FPA for $L\ge10$ \\
\hline
\cite{MA_Covert_Mao2025_UAV,MA_Covert_Yang2026} & UAV-mounted MA array; covert DFRC with colluding wardens & Warden channels & P & Covert (sum) rate under radar SINR / BCD, SDR, MMSE & Joint trajectory design; generalized-Erlang DEP for colluding wardens \\
\hline
\multicolumn{6}{|l|}{\cellcolor{gray!15}\textit{Anti-jamming and combined attacks (Sec.~\ref{sec:ma_antijam})}} \\
\hline
\cite{MA_AntiJam_Tang2025,MA_AntiJam_Zhang2026} & Rx MAs at Bob; multiple jammers & Jammer channels & N & Output SINR / MLP, deep unfolding & Near-optimal mitigation at negligible online cost \\
\hline
\cite{MA_AntiJam_Chen2026} & Rx MAs, uplink; jammers with unknown channels & None (sample covariance) & Y & Output SINR / MVDR, trust region & Local surrogate provably accurate; two-timescale updates \\
\hline
\cite{MA_Secrecy_Zhai2026_Alt} & Tx MAs at BS and Rx MAs at users; jammer + multiple Eves & Perfect (errors swept) & N & Min.\ secrecy rate under jamming / BCD & Tx movement counters leakage, Rx movement counters jamming \\
\hline
\cite{MA_Secrecy_Maghrebi2025,MA_AntiJam_Hu2026} & Attacker-side MAs: MA jammer; MA legitimate jammer vs adaptive transmitter & Victim channels & N & Sum-rate loss, outage / AO & MA jammer 30\% more sum-rate loss and 25\% more outage than FPA jammer \\
\hline
\multicolumn{6}{|l|}{\cellcolor{gray!15}\textit{Secure ISAC (Sec.~\ref{sec:ma_isac})}} \\
\hline
\cite{MA_SecureISAC_Cao2026} & Tx MAs, RIS-ISAC; eavesdropping target; beampattern floor & Perfect & N & Secrecy rate / SCA, SDR, PSO & Secrecy improves over FPA; a tighter sensing constraint reduces the achievable secrecy rate \\
\hline
\cite{MA_SecureISAC_Ma2025} & MAs at users, RIS-ISAC; eavesdropping target; radar-SNR floor & Perfect & N & Sum rate under leakage-SINR cap / penalty, MM & $\approx$30\% over FPA; saturates above $3.5\lambda$ \\
\hline
\cite{MA_SecureISAC_Chen2025} & Tx MAs, STAR-RIS ISAC; Eves in both half-spaces & Perfect & N & Max--min secrecy rate / SDR, SCA & Gain widens with SNR and element count \\
\hline
\cite{MA_SecureISAC_Nguyen2025} & Tx MAs, 1-D; beampattern floor in four directions & Perfect & N & Worst-case secrecy rate / closed-form SCA & +55\% over FPA \\
\hline
\cite{MA_SecureISAC_Bian2026} & Discrete Tx/Rx MAs, active RIS; eavesdropping target; CRB floor & Imperfect DoA interval & N & Max--min secrecy rate / AO + D3QN, TD3 & $\approx$30\% over FPA; AO initializer halves training episodes \\
\hline
\cite{MA_SecureISAC_LeHung2025} & Tx MAs, 1-D; radar-SINR floor; tracking target & Bounded error & P & Worst-case secrecy rate / PPO & 4 MAs match 8 FPAs; sensing floor 5$\to$20\,dB costs 9\% vs 27\% (FPA) \\
\hline
\cite{MA_SecureISAC_Chen2026,MA_SecureISAC_Chen2026_Sensing} & Robust MA-ISAC; sensing-assisted two-stage design & Bounded error / CRB-derived & N & Radar SINR, secrecy rate / BCD, SCA, FP & Positions shape the CRB of the Eve parameters; sensing supplies the Eve information \\
\hline
\cite{MA_Secrecy_Sun2026} & Dual-scale beams: wide-beam isolation, narrow-beam encryption & Worst case & N & Secrecy, key rate, CRB / conceptual & Beamwidth becomes a design variable \\
\hline
\multicolumn{6}{|>{\raggedright\arraybackslash}p{17.32cm}|}{BS: base station; D3QN: dueling double deep Q-network; DoA: direction of arrival; DQN: deep Q-network; FA: fluid antenna; KL: Kullback--Leibler; MLP: multilayer perceptron; MMSE: minimum mean-square error; PDD: penalty dual decomposition; PPO: proximal policy optimization; SDP: semidefinite program; TD3: twin-delayed deep deterministic policy gradient; Tx/Rx: transmit/receive. Time: as in Table~\ref{tab:ma_lit_passive}.} \\
\hline
\end{tabular}
\vspace{-0.25cm}
\end{table*}

\subsection{Lessons Learned}
\label{sec:ma_lessons}
Tables~\ref{tab:ma_lit_passive} and~\ref{tab:ma_lit_other} catalog the
reviewed studies, and the lessons fall along the three axes.
\begin{itemize}
\item \emph{Space.} Positioning changes both channel gains and Bob--Eve
alignment, pays most when Eve is angularly close to Bob or the channel is
rich, and levels off over far-field regions of a few wavelengths. Separation
on a shared bearing needs a near-field aperture, frequency diversity, or
symbol-level modulation.
\item \emph{Time.} Actuation latency and movement energy separate idealized
gains from deployment, so two-timescale control and prediction are the
operating modes, and prediction error belongs in the security constraint.
\item \emph{Information.} Most gains assume perfect Eve or warden CSI.
Bob-only design with null-space AN can still improve secrecy
\cite{MA_Secrecy_Cheng2025}, and sensing-assisted designs have begun to supply
Eve information instead of assuming it \cite{MA_SecureISAC_Chen2026_Sensing}.
\item \emph{Adversary.} Transmit-side movement controls leakage and
receive-side movement mitigates jamming, while an MA-equipped jammer exploits
the same mechanism \cite{MA_Secrecy_Maghrebi2025}, so fixed-adversary margins
are upper bounds. No MA prototype has yet been used in a security experiment.
\end{itemize}

\section{Fluid Antenna Systems for Physical-Layer Security}
\label{sec:fas}

An FAS realizes spatial reconfiguration by selecting among ports, positions, or radiation states within a prescribed aperture, typically under software control and, for pixel and switched designs, at electronic speed \cite{FAS_Foundation_Zhang2025,tong2025designs}. In the view of Section~\ref{sec:sti_problem}, its feasible set is a discrete subset of the corresponding MA region, so its secure design adds port or state selection and switching control, subject to discrete activation, latency, coupling, and hardware constraints. These motivate mixed-integer, alternating, or learning-based approaches to strengthen legitimate channels, reduce leakage, suppress malicious interference, and vary the adversary's received signal representation. As noted in Section~\ref{sec:sti_space}, the gain depends on the aperture's effective spatial diversity rather than on the nominal number of ports \cite{tong2025designs,pakravan2026fluid,FAS_Foundation_RamirezEspinosa2024,zhang2026csi}. Table~\ref{tab:fas_pls_comparison} summarizes the FAS security directions reviewed below.

\subsection{Information-Theoretic Secrecy Performance Analysis}\label{sec:fas_secrecy_analysis}
Analytical studies characterize how port selection changes the statistical
advantage of the legitimate channel through the ESR and SOP of
Section~\ref{sec:pls_metrics}, and their conclusions depend on the
port-correlation model, the spatial capability granted to Eve, and the CSI
assumed.

\subsubsection{Foundations under Correlated Ports}
\label{subsubsec:fas_correlated_secrecy}
The SOP analysis in \cite{FAS_Secrecy_VegaSanchez2024} shows that maximum-gain
port selection lets Bob avoid unfavorable local fading without activating
multiple RF chains, and the copula-based framework of
\cite{FAS_Secrecy_RostamiGhadi2024} equips both Bob and Eve with planar FAS
and separates the marginal fading distributions from their dependence
structure, so that ESR and SOP can be evaluated under arbitrarily correlated
fading. A complementary line reduces modeling complexity by grouping ports
into correlation blocks \cite{FAS_Foundation_RamirezEspinosa2024}, which
explains why densely sampled states within a block add little diversity while
states in different blocks offer distinct spatial opportunities. The variable
block-correlation model of \cite{FAS_Secrecy_Wu2026_Alt} lets the dependence
structure vary across the aperture, which suits asymmetric geometries and
nonuniform scattering. Block-based models offer lower complexity and a clearer
spatial interpretation, whereas the copula approach offers greater statistical
generality.

\subsubsection{Extensions: Impairments, RIS, and Aerial Links}
\label{subsubsec:fas_impairments}
A second line asks whether the predicted benefit survives energy constraints,
multiuser interference, channel uncertainty, and nonideal hardware.
Wireless-powered NOMA couples port selection with energy harvesting and
successive interference cancellation (SIC) \cite{FAS_Secrecy_Ghadi2025_NOMA},
and correlated surface-wave leakage in enormous FAS (E-FAS) creates secrecy saturation
\cite{FAS_Secrecy_Ghadi2026}. Acquisition is addressed by minimum mean-square
error (MMSE) estimation with scaling-error analysis \cite{FAS_Secrecy_Cengiz2026}
and by reconstructing the port-domain channel from partial observations
through a low-dimensional modal subspace \cite{zhang2026csi}, and more ports
and RIS elements cannot remove a residual RF-distortion floor under
transceiver impairments \cite{FAS_SecureHardware_Wu2026}. Correlation is
therefore only one source of saturation, and acquisition, state-dependent loss,
delay, and distortion decide whether a favorable state can be activated within
the coherence interval.

RIS-assisted FAS combines a central-limit model of the reflected signal with
block-correlated ports \cite{lai2024fas}, and secrecy analyses with an
FAS-equipped Eve follow through copulas \cite{FAS_Secrecy_Ghadi2025} and a
secure block-correlation model \cite{FAS_Secrecy_Zheng2025}. Both configure the
RIS for Bob and then select the strongest port, which can remain suboptimal,
and a reflected path that strengthens Bob can also strengthen Eve. Aerial and
satellite links add geometry and mobility, so terrestrial correlated-Rayleigh
models cannot be transferred directly \cite{jiang2025dynamic}, and the
satellite-terrestrial rate-splitting multiple access (RSMA) design of
\cite{FAS_Secrecy_Li2026} does not yet model Doppler, shadowing, or
reconfiguration latency.
\subsection{Secure Port Selection and Beamforming Optimization}
\label{subsec:fas_secure_optimization}
Optimization-based designs instantiate \eqref{eq:generic_sra_pls} with the
active ports or antenna positions as $\mathbf{s}$ and the information
beamformer, AN covariance, and power allocation as $\mathbf{w}$
\cite{FAS_Secrecy_Tang2023,FAS_Secrecy_Li2025,FAS_Secrecy_Feng2025,FAS_Secrecy_Wu2026,mai2024secure,zhang2025artificial,FAS_Secrecy_Chen2026}.

\subsubsection{Security-Aware Port Selection and Joint Beamforming}
The pioneering design in \cite{FAS_Secrecy_Tang2023} shows that state
selection at the receiver provides a secrecy advantage over FPA
reception by exploiting local differences between the legitimate and
eavesdropping channels, and \cite{FAS_Secrecy_Li2025} jointly adjusts the
fluid-antenna configuration and the transmit beamformer to suppress leakage
under a legitimate-rate requirement. In NOMA, \cite{mai2024secure} optimizes
the antenna positions at the BS and at the users together with
secure beamforming, so that reconfiguration both suppresses Eve and reshapes
the channel differences that SIC requires. Its continuous-position model does
not describe a discrete switched FAS, and the AO between beamforming and
positions converges only to a stationary point.

\subsubsection{Robust, Near-Field, and Latency-Aware Designs}
When the selected state cannot be activated instantaneously or Eve's channel
is uncertain, the design must change. The trajectory-aware design of
\cite{FAS_Secrecy_Feng2025} includes the movement path and repositioning delay
of a mechanical fluid antenna, and the aerial design of \cite{FAS_Secrecy_Wu2026}
encloses arbitrarily shaped Eve uncertainty regions in convex hulls and finds
that reconfiguration improves the geometry while AN becomes more effective as
power grows. Near-field designs separate Bob and Eve at similar bearings but
different ranges \cite{zhang2025artificial,FAS_Secrecy_Chen2026}, at the price
of accurate geometry and calibration. Decision latency is the third concern.
The DQN of \cite{FAS_Secrecy_Chen2026} shortens the decision, but a trained
policy can fail under unseen geometries or adversaries, and the hardware and
artificial intelligence co-design of \cite{FAS_SecureHardware_Ismail2026}
shows that a nominally optimal port becomes ineffective when sensing,
inference, signaling, and switching complete after the channel has changed.
Secure FAS optimization should therefore compare end-to-end secrecy after
acquisition and control latency rather than the objective under instantaneous
reconfiguration.
\subsection{Cooperative Jamming with FAS}
\label{subsec:fas_cooperative_jamming}
Cooperative jamming lets a friendly node transmit structured or artificial
interference to degrade Eve, and an FAS at Bob adds a control dimension by
selecting a state that strengthens the desired signal, reduces self-inflicted
jamming, or improves the separation between the legitimate and eavesdropping
channels. In the coding-enhanced framework of \cite{FAS_Secrecy_Xu2024}, Bob
exploits the known structure of the coded jamming signal together with port
selection, so that Eve faces both an unfavorable spatial state and a jamming
signal whose structure is more accessible to the legitimate receiver. The
advantage requires reliable knowledge of the coding structure, synchronization
with Alice and the jammer, and port selection completed before the spatial
state changes, and an Eve with multiple antennas or its own FAS can combine
observations across states to suppress part of the interference. The uplink
design of \cite{FAS_Secrecy_Joe2026} relaxes the usual assumption of perfect
cancellation of the friendly signal and instead uses reconfiguration at Bob to
control the residual jamming level, which suits low-complexity
IoT networks.
\subsection{Modulation-Domain Security: Index Modulation and Channel-Based Encryption}
\label{subsec:fas_modulation_security}
Modulation-domain security uses FAS states not only to improve the channel but
to alter how information is represented over the air. Antenna positions,
transmitter states, or receiver ports carry additional bits, and channel-based
encryption or sub-symbol switching varies the relation between transmitted
symbols and received observations. These mechanisms raise Eve's ambiguity
without a proportional increase in RF chains, but ambiguity is not
confidentiality, because Eve can estimate the state-dependent mapping from
pilots, known symbols, or observations collected across states.

\subsubsection{Secure Index Modulation}
Index modulation embeds information in an activated port, antenna position, or
joint transmit-receive state \cite{zhu2024index,yang2024position}, and
grouping or robust detection designs control the detection complexity
\cite{guo2025fluid2}. A lower detection reliability at an unintended receiver
is not a PLS guarantee. The joint transmitter-spatial and receiver-port index
modulation of \cite{FAS_Secrecy_Liu2025} expands the set of signal mappings
while forcing Eve to infer several coupled state variables, which increases
the detection disparity between Bob and Eve at the price of a larger detection
space at Bob and a dependence on accurate knowledge of the active mapping.
Index separability depends on port geometry, channel correlation, grouping
strategy, and receiver design \cite{FAS_Secrecy_Chen2024}, and these same
properties decide whether Eve experiences genuine uncertainty or merely a
higher initial decoding cost. Evaluations should therefore report
mutual-information leakage, mapping entropy, pilot exposure, state reuse, and
robustness against an FAS-equipped or multi-antenna Eve, rather than Eve's
bit-error rate (BER) alone.

\subsubsection{Channel-Based Encryption and Fast Port Switching}
\label{subsubsec:fas_channel_encryption}
The dynamic channel encryption of \cite{FAS_Secrecy_Martinez2025} transforms
the transmitted signal through the port-dependent channel response, so that
Bob recovers the information with the expected spatial-channel state while Eve
observes a changing and mismatched mapping. Its security depends on the
entropy and temporal variation of the state sequence, since states that are
reused or revealed through pilots let Eve estimate the transformation. The
sub-symbol scheme of \cite{FAS_Secrecy_Qu2026} divides each symbol into periods
in which different ports are activated with their own precoding factors, which
creates observations that vary across sub-symbols even when the information
symbol is unchanged and makes a stable equivalent channel harder for Eve to
reconstruct. Channel variation should nevertheless not be equated with a
cryptographic key. A complete assessment must state how the state sequence is
generated, how Bob learns or predicts it, how often it is reused, and how much
Eve learns from pilots and repeated observations, and it must include the
switching loss, transients, and calibration errors of pixel reconfiguration
\cite{FAS_Foundation_Zhang2025,tong2025designs,pakravan2026fluid}.
\subsection{Covert Communications with FAS}
\label{subsec:fas_covert_communications}
Covert design conceals the existence of a transmission from Willie while
keeping Bob's reception reliable, and an FAS improves the constraint
\eqref{eq:covertness} by selecting or varying states that preserve Bob's
reception while reducing the statistical distinction between Willie's
observations with and without transmission. The joint secure-and-covert design
of \cite{FAS_Covert_Yao2025} treats secrecy and covertness as distinct but
coupled objectives. A state that weakens Eve does not necessarily minimize the
evidence at Willie, and a state that raises Willie's detection error can lower
Bob's rate, so positions must be optimized jointly with the transmission
parameters. The trajectory-embedded index modulation of
\cite{FAS_Covert_Liu2026} conveys information partly through the selected
position or trajectory index, which makes Willie's observation depend on a
changing configuration, although movement time, tracking, and the strong
correlation of nearby positions limit the attainable uncertainty. State variation and degraded decoding do not by themselves establish
covertness. Detection-error or divergence constraints must be evaluated
under an explicit model of Willie's observations and state knowledge.

A second direction combines FAS with additional mechanisms. The absorptive RIS
of \cite{FAS_Covert_Li2026} attenuates or reshapes the near field observed by
Willie while the FAS selects a favorable local state for Bob, at the price of
accurate geometric CSI and coordinated RIS-FAS control. The full-duplex design
of \cite{MAFAS_Covert_Jia2026} lets Bob jam Willie while fluid or movable
antennas set the spatial configuration, with residual self-interference as the
main cost, and its conclusions for mechanically moved antennas should not be
transferred to fast-switching discrete ports without accounting for latency.
The aerial design of \cite{wei2026fluid} coordinates platform deployment and
antenna configuration against an active Willie, where blockage and rapidly
changing air-to-ground channels make fixed covert designs unreliable, but
Doppler, channel aging, and state-control delay must then be modeled with
time-evolving channels \cite{jiang2025dynamic}.
\subsection{Secure and Covert ISAC with FAS}
\label{subsec:fas_secure_isac}
In ISAC the sensing waveform is deliberately directed at objects in the
environment, so a target or an external observer can exploit it for
eavesdropping or detection, and FAS reconfiguration adds a control dimension by
selecting states that jointly shape the communication, sensing, leakage, and
detection channels. Communication-oriented joint designs show that the state
minimizing communication power or maximizing sensing quality is not the state
that optimizes the other function \cite{zou2024shifting}, but they do not
model leakage. The joint precoding and port-selection framework of
\cite{FAS_SecureISAC_Salem2026} maximizes the sum secrecy rate under a sensing
requirement and treats the FAS configuration as part of the secure ISAC
precoder, solving the mixed discrete-continuous problem by FP and SCA with ZF,
greedy selection, and trace-inverse minimization as low-complexity
alternatives. The target-as-Eve model of \cite{FAS_SecureISAC_Li2026} shows
that improving the illumination directly increases the target's decoding
capability, the UAV design of \cite{FAS_SecureISAC_Lu2026} makes platform
deployment, FAS configuration, sensing coverage, and secrecy rate mutually
dependent, and the RSMA design of \cite{FAS_SecureISAC_Zhang2025} uses the common stream as both
useful information and structured interference against Eve.

Covert ISAC adds the detection-error constraint to Bob's rate, Eve's leakage,
and sensing quality, and the state space spanned by pixel configurations,
hybrid beamformers, and sensing covariances makes conventional AO expensive.
The hierarchical KAN-Pointformer of \cite{FAS_Covert_Shi2026}, built on
Kolmogorov--Arnold networks, processes
pixel-based states as structured high-dimensional inputs, and the generative
adversarial framework of \cite{FAS_Covert_Wang2026} trains the controller
against a discriminator that approximates Willie's detector rather than
against a fixed radiometer. The multi-UAV architecture of
\cite{zhang2026covert} coordinates aerial mobility and FAS states against
several wardens, where covertness averaged across positions can hide a
trajectory segment in which one warden detects reliably.
\subsection{Anti-Jamming, Proactive Monitoring, and Secret-Key Generation}
\label{subsec:fas_active_security_key_generation}
Beyond passive protection, FAS reconfiguration supports active defense,
legitimate surveillance, and key establishment, which exploit the same
aperture under different threat models and metrics.

\subsubsection{Anti-Jamming}
Because the desired and interfering signals vary differently across the
aperture, the fast port switching of \cite{luo2025fluid} moves the receiver to
a port that keeps the desired signal while avoiding a local interference
maximum, with a single RF chain. The port must be identified within the
coherence intervals of both the jammer and the channel, so probing, decision,
and switching latency reduce the gain, and the latency results of
\cite{zhang2026csi,FAS_SecureHardware_Ismail2026} indicate that the number of
ports observed and the age of the channel information should be part of the
evaluation. When the desired and jamming channels remain correlated across the
aperture, a single-end FAS has limited control. The low-altitude design of
\cite{FAS_AntiJam_Guo2026} exploits the geometry of aerial links, and the
dual-end design of \cite{guo2026dual} places fluid antennas at both ends of an
air-ground link, which adds DoF at the price of acquisition and coordination
overhead. Adaptive jammers, pilot contamination, wideband interference, and
switching transients remain to be evaluated, and the predicted interference
minima can be trusted only once coupling and calibration errors are included
\cite{tong2025designs,pakravan2026fluid}.

\subsubsection{Proactive Monitoring and Secret-Key Generation}
\label{subsubsec:fas_secret_key_generation}
Proactive monitoring equips a legitimate monitor, which must decode a
suspicious link and jam it when necessary, with spatial reconfiguration. In
\cite{FAS_Foundation_Yao2024}, the monitor selects its antenna position to
reduce the monitoring outage, improving the monitoring channel without the
higher jamming power that would disrupt the suspicious receiver or reveal the
monitor. Because the monitor must decode the very transmission it disrupts,
the optimal state balances monitoring-channel quality, self-interference, and
the response of the suspicious link. Physical-layer SKG derives keys from
reciprocal channel observations, and slowly varying or highly correlated
environments limit the key rate. The framework of \cite{guo2025fluidkey}
adjusts antenna positions to create more favorable reciprocal observations
rather than selecting the strongest communication state, and
\cite{FAS_SecretKey_Huang2026} relates the key rate of an FAS-assisted
multi-antenna BS to the mutual information between legitimate
channel estimates under independent and correlated ports. Both establish SKG
potential under modeled reciprocal channels rather than a complete protocol.
Quantization, reconciliation, and privacy amplification reduce the usable key
rate, port-switching delay and RF non-reciprocity raise key disagreement, and
an active adversary can contaminate probing or manipulate the selected
states, so future studies should report key disagreement, entropy after
reconciliation, privacy leakage, and resistance to active attacks in addition
to the analytical key rate.
\subsection{Lessons Learned}
\label{sec:fas_lessons}
Table~\ref{tab:fas_pls_comparison} summarizes the FAS directions, and the
lessons again fall along the three axes.
\begin{itemize}
\item \emph{Space.} The benefit comes from effective spatial diversity, not
from the nominal port count, because nearby states are statistically redundant
\cite{FAS_Secrecy_RostamiGhadi2024,FAS_Secrecy_Wu2026_Alt,FAS_Foundation_RamirezEspinosa2024}.
Evaluations should report the aperture, port geometry, correlation model, and
the spatial capability granted to Eve.
\item \emph{Time.} Electronic switching enables modulation-domain security,
covert state randomization, and monitoring
\cite{FAS_Secrecy_Liu2025,FAS_Secrecy_Martinez2025,FAS_Covert_Yao2025,FAS_Foundation_Yao2024},
but probing, decision, switching, and settling decide whether a favorable state
is reached within the coherence interval
\cite{FAS_Secrecy_Cengiz2026,FAS_SecureHardware_Ismail2026,zhang2026csi}.
\item \emph{Information.} Statistics-based FAS secrecy analysis suits passive
IoT eavesdroppers, but state variation is not a key, and Eve can learn a
reused mapping from pilots or repeated observations.
\item \emph{Adversary.} Port selection that helps Bob is equally available to
an FAS-equipped Eve or warden, so protection against such adversaries must be
designed together with authentication and adaptive anti-jamming and validated
on FAS prototypes.
\end{itemize}
\begin{table*}[t] 
\centering 
\caption{\normalfont\scshape Comparison of Major FAS-Enabled PLS Directions} \label{tab:fas_pls_comparison} 
\renewcommand{\arraystretch}{1.18}
\setlength{\tabcolsep}{2.5pt}

\begin{tabular}{|
>{\raggedright\arraybackslash}p{2.5cm}|
>{\raggedright\arraybackslash}p{3.5cm}|
>{\raggedright\arraybackslash}p{3.5cm}|
>{\raggedright\arraybackslash}p{3.5cm}|
>{\raggedright\arraybackslash}p{3.5cm}|} 
\hline 

\cellcolor{myblue}\textbf{Security Direction} &
\cellcolor{myblue}\textbf{FAS Mechanism} & 
\cellcolor{myblue}\textbf{Principal Advantage} & 
\cellcolor{myblue}\textbf{Key Limitations} & 
\cellcolor{myblue}\textbf{Potential Solutions}
\\ 
\hline
\hline

Secrecy analysis and optimization \cite{FAS_Foundation_RamirezEspinosa2024,zhang2026csi,FAS_Secrecy_RostamiGhadi2024,FAS_Secrecy_VegaSanchez2024,FAS_Secrecy_Wu2026_Alt,FAS_Secrecy_Ghadi2025_NOMA,FAS_Secrecy_Cengiz2026,FAS_SecureHardware_Wu2026,FAS_Secrecy_Zheng2025,FAS_Secrecy_Ghadi2025,FAS_Secrecy_Li2025,FAS_Secrecy_Feng2025,FAS_Secrecy_Wu2026,FAS_SecureHardware_Ismail2026,FAS_Secrecy_Ghadi2026,FAS_Secrecy_Li2026,mai2024secure,zhang2025artificial,FAS_Secrecy_Chen2026} & Correlated-port selection; position control; joint beamforming; AN & Correlation-aware secrecy characterization; flexible legitimate-channel enhancement; leakage suppression & Correlation saturation; ideal full-port CSI; optimization complexity; control latency & Spatial-rank-aware modeling; partial-port CSI reconstruction; robust optimization; low-latency selection \\ 

\hline Cooperative jamming \cite{FAS_Secrecy_Xu2024,FAS_Secrecy_Joe2026} & Coded jamming; jamming-aware port selection; residual-interference suppression & Spatial separation of desired and jamming channels; reduced self-inflicted interference & Residual jamming; correlated links; distributed coordination; Eve combining & Joint port-power design; imperfect-cancellation modeling; distributed synchronization; adaptive-Eve evaluation \\ 

\hline Modulation-domain security \cite{FAS_Secrecy_Liu2025,FAS_Secrecy_Martinez2025,FAS_Secrecy_Qu2026,FAS_Secrecy_Chen2024,zhu2024index,yang2024position,guo2025fluid2} & Port and position indices; channel-dependent mapping; sub-symbol precoding; fast switching & Embedded confidentiality; additional spatial information dimension; limited RF chain requirement & Pilot exposure; state reuse; mapping inference; switching transients; side-channel leakage & Randomized mappings; adaptive state hopping; leakage-aware design; hybrid cryptographic protection \\ 

\hline Covert communication \cite{FAS_Covert_Liu2026,FAS_Covert_Yao2025,FAS_Covert_Li2026,MAFAS_Covert_Jia2026,wei2026fluid}& State randomization; trajectory control; absorptive RIS; full-duplex jamming & Joint communication and transmission concealment; spatial uncertainty at Willie & State-aware Willie; long observations; average-only covertness; channel aging & Worst-case covertness; detector-aware optimization; state-sequence randomization; dynamic channel control  \\

\hline Secure and covert ISAC  \cite{FAS_SecureISAC_Salem2026,FAS_SecureISAC_Li2026,FAS_SecureISAC_Lu2026,FAS_Covert_Shi2026,FAS_Covert_Wang2026,zhang2026covert,FAS_SecureISAC_Zhang2025,zou2024shifting} & Joint port activation; precoding; sensing covariance; RSMA; learning-based control & Joint control of sensing, communication, secrecy, and covertness & Coupled objectives; target-as-Eve conflict; high complexity; learning generalization & Robust multi-objective design; constraint-safe learning; independent detector testing; low-complexity control \\ 

\hline Active security and key generation \cite{FAS_AntiJam_Guo2026,luo2025fluid,guo2026dual,FAS_Foundation_Yao2024,guo2025fluidkey,FAS_SecretKey_Huang2026} & Fast anti-jamming switching; proactive jamming; reciprocal probing; sparse port activation & Interference avoidance; enhanced legitimate monitoring; controllable reciprocal randomness & Adaptive attacks; self-interference; RF non-reciprocity; reconciliation leakage & Game-theoretic control; active-attack detection; reciprocity calibration; privacy amplification \\ 
\hline
\end{tabular}
\end{table*}

\section{Pinching-Antenna Systems for Physical-Layer Security}
\label{sec:pass}

A PASS feeds electromagnetic energy through a dielectric waveguide and forms controllable radiation points by clamping small dielectric particles called pinching antennas (PAs) at desired locations along the guide.
Its security value derives from its extended spatial reach.
Compared with compact wavelength-scale MA and FAS implementations,
PASS can more substantially alter propagation distance and LoS
availability \cite{PASS_Foundation_Liu2026,PASS_Foundation_Yang2026}.
Multi-PA configurations support range-dependent focusing when the
active aperture and user distances require a spherical-wave model.
Practical limitations include guided attenuation, position uncertainty,
and leakage between untrusted users. Direct interception of guided
signals requires a separate access or coupling model.


\subsection{Secrecy Performance Analysis}
\label{sec:pass_secrecy_analysis}
Foundational PASS security studies derive closed-form expressions for average secrecy capacity, strictly positive secrecy capacity probability (SPSC), and SOP for the basic wiretap channel in which a single PA conveys confidential information to Bob while Eve intercepts via a shared channel \cite{PASS_Secrecy_Badarneh2026}.
Reducing the PA height above Bob strengthens Bob's link and can improve its path-loss advantage over a horizontally displaced Eve.

Analytical work has moved quickly to expose practical impairments that ideal placement models conceal. Outdated CSI due to Eve mobility and quantized feedback due to a limited return channel both degrade the secrecy rate, but PASS exhibits substantially smaller relative degradation than FPAs at the same power budget and antenna count \cite{PASS_Secrecy_Cengiz2026}.
Pinch-position activation uncertainty, caused by hardware tolerances and environmental perturbations, introduces statistical dependence between the Bob and Eve SNRs. A Gaussian copula model yields tractable approximate SOP bounds and confirms that PASS retains a positive secrecy margin even under spatial inaccuracies \cite{PASS_Secrecy_Pakravan2026}.
In-waveguide attenuation can change the optimal PA position: moving closer to Bob may increase guided loss if the PA moves farther from the feed. Closed-form upper and lower bounds on SOP and ergodic secrecy capacity under a realistic lossy guide model show that PASS still outperforms conventional FPA systems \cite{PASS_Secrecy_Zhang2026_Alt}.

A model that omits guided attenuation may therefore predict a PA location that is suboptimal on hardware, and spatial uncertainty is more consequential in the near field, where a small position error changes phase and focal distance at once.
An important special case is the NOMA internal-eavesdropping scenario, where SIC decoding gives a nearby user partial access to the distant user's signal. Closed-form SOP derivations for PA-assisted NOMA downlinks with an untrusted near user indicate that optimizing PA power coupling beyond fixed equal or proportional models substantially curtails internal leakage \cite{PASS_Secrecy_Chi2025}.

\subsection{Secrecy-Oriented Placement, Beamforming, and Power Allocation}
\label{sec:pass_secure_design}
The principal design stream in PASS security jointly optimizes PA positions along one or more waveguides, baseband beamforming vectors, and power allocation.
For a single-waveguide scenario, the secrecy rate maximization can be solved in closed form under a simplified channel model. The multi-waveguide case with AN requires AO or approximation-based solvers \cite{PASS_Secrecy_Zhu2026, PASS_Secrecy_Papanikolaou2025}.
A PA-wise successive tuning (PAST) algorithm achieves constructive signal superposition at Bob while guaranteeing destructive combination at Eve, whereas two multi-waveguide configurations, namely waveguide division (WD) and waveguide multiplexing (WM), offer a trade-off between implementation complexity and secrecy performance \cite{PASS_Secrecy_Zhu2026}.
A game-theoretic view models multi-PA cooperation as a coalitional game and uses Shapley values to quantify each PA's marginal security contribution \cite{PASS_Secrecy_Wang2026}.

Robust PASS design must account for errors in the geometry used to
configure radiation points. Geometry-aware uncertainty sets model
Eve-position and array-orientation errors. A framework combining BCD,
MM, and the S-procedure jointly optimizes beamforming, AN covariance,
and PA positions, improving sum rate under secrecy constraints over
the FPA benchmark \cite{PASS_Secrecy_Zhao2026}.
The same study accounts for blockage geometry, which affects LoS
availability at Bob and Eve.

Modulation-domain security extends PASS beyond beamforming. Pinching-antenna-enabled index and directional modulation (PA-IDM) embeds confidential bits simultaneously in baseband symbols and receiver indices, while repositioning PAs steers the beam toward Bob and injects AN into undesired directions \cite{PASS_Secrecy_Zhong2026}. A cascaded far-to-near-field link that combines RIS-controlled far-field propagation with a PA-controlled near-field radiator achieves joint sum secrecy rate maximization via damped AO \cite{PASS_Secrecy_Bao2026}.
UAV-PASS integration jointly optimizes the PA positions, transmit power, and UAV trajectory via constructive phase alignment (CPA) and SCA, raising the ASR over FPA baselines \cite{PASS_Secrecy_Zhang2026}.
Meta-learning has been proposed for non-stationary environments where the optimization landscape changes with user mobility \cite{PASS_Secrecy_Musri2025}, though learned policies must retain robust constraints when the geometry departs from the training distribution.

\subsection{Multiuser Secure PASS: NOMA, Internal Eavesdropping, and Multicast}
\label{sec:pass_multiuser}
Multiuser PASS inherits the internal-eavesdropping risk of broadcast
transmission, including NOMA. In conventional downlink NOMA, the
stronger-channel user typically decodes the higher-power stream
intended for the weaker-channel user before decoding its own stream.
If that user is untrusted, the secrecy formulation must account for
its decoding capability. Direct interception of guided fields is a
separate threat requiring physical access or an explicit coupling model.
PA-assisted NOMA designs address this by jointly optimizing power allocation and PA positions, exploiting the flexibility of PAs to reconfigure channel gains so that the legitimate receiver's secrecy rate is maximized subject to SIC constraints
\cite{PASS_Secrecy_Wang2026_NOMA, PASS_Secrecy_Chi2025}.
In \cite{PASS_Secrecy_Wang2026_NOMA}, a closed-form optimal power allocation combined with an element-wise PA position algorithm yields a significant secrecy gain over FPA-based NOMA.

Secure multicast presents a core challenge in balancing simultaneous coverage of legitimate users with spatial confinement to restrict unintended reception. An AO framework with SDR and MM-based element-wise sequential updates handles single-group and multi-group multicast scenarios.
Key findings show that PASS consistently outperforms fixed-location architectures, with the advantage widening at larger service regions, more eavesdroppers, and larger PA arrays \cite{PASS_Secrecy_Shan2026}.
A practical formulation of the shared-waveguide problem should state which users are trusted, whether they collude, and whether the guided signal can be probed at unused or compromised pinch points.

\subsection{Covert Communications with PASS}
\label{sec:pass_covert}

PASS is particularly well suited to covert communication because near-field focusing can produce a strong spatial signal minimum at a warden located on Bob's bearing but at a different distance, an isolation that far-field beamforming cannot achieve.

The single-waveguide closed-form position that maximizes the covert rate under a DEP constraint is extended in \cite{PASS_Covert_Jiang2026} to multi-waveguide pinching beamforming solved by PSO, which shows that meter-scale mobility can satisfy covertness even when the warden has a better average channel than Bob.
A separate framework combines extended Kalman filter (EKF) warden tracking with DRL PA control, converting warden mobility into a temporally correlated process and outperforming greedy and search-based baselines \cite{PASS_Covert_Jiang2026_Alt}.

Near-field multi-waveguide PASS maximizes the worst-user covert rate under a KL covertness constraint using the non-dominated sorting genetic algorithm II (NSGA-II) for PA placement and SCA-based second-order cone programming (SOCP) beamforming, achieving a 17--18\,bit/s/Hz gain over a ULA without the AN power penalty typically incurred in far-field covert designs \cite{PASS_Covert_Agullana2026}.
Against distributed cooperative wardens that fuse local binary decisions by majority voting, \cite{PASS_Covert_He2026} derives closed-form per-warden DEP expressions from probability-generating functions, and an MM-BCD-SCA algorithm then maximizes the covert rate under the resulting nonconvex DEP constraint.
Additional settings include uplink covert backscatter communication where PA positioning resolves the double near-far
harvesting/transmission trade-off \cite{PASS_Covert_Wang2026}, and covert multicast
where a PA-assisted ISAC system uses sensing signals to detect the potential warden before configuring the covert link \cite{PASS_Covert_He2025}.

\subsection{Secure ISAC with PASS}
\label{sec:pass_isac}
Secure PASS-ISAC uses the same distributed PA array for both user service and target sensing. A DFRC BS connected to multiple waveguides serves downlink users while sensing malicious targets. PA locations are optimized first. Optimal information beamforming and AN covariance are then designed to maximize sensing performance subject to per-user secrecy and power constraints
\cite{PASS_SecureISAC_Illi2026}. The PASS advantage over a conventional ULA stems from the ability to place PAs near each user, reducing the beam broadening that would otherwise expose the sensing signal to non-target receivers.

Reinforcement learning addresses the combinatorial array-partitioning subproblem. A DQN approach partitions the PA array into transmit and receive sub-arrays under binary constraints, while SDR, generalized Rayleigh quotient, and MMSE beamforming optimize the remaining precoding variables. The DQN-enabled system achieves a 35.72\% improvement in secrecy sum rate over FPAs and reduces the required antenna count by 69.70\% \cite{PASS_SecureISAC_Li2026}.
The covert multicast design of \cite{PASS_Covert_He2025}, discussed in Section~\ref{sec:pass_covert}, shows the reverse synergy, in which sensing serves the covertness requirement.

PASS offers a natural platform for sensing-aided security because its radiation points can sample an extended indoor environment. An inherent trade-off exists between sensing coverage and secrecy localization, as broad illumination aids in locating clandestine adversaries, whereas sharp near-field focusing minimizes spatial power leakage. Sequential designs that alternate between exploration and confidential transmission may therefore be more appropriate than a single static PA configuration.

\subsection{Lessons Learned}
\label{sec:pass_lessons}
Table~\ref{tab:pass_lit} catalogs the PASS studies, and the lessons are as
follows.
\begin{itemize}
\item \emph{Space.} PASS relocates radiation points over meter-scale guides and
so changes propagation distance and LoS availability more than compact MA and
FAS implementations, a gain that persists when local fading offers little
diversity and that suits indoor industrial IoT.
\item \emph{Time and impairment.} Guided attenuation and pinch-position error
need architecture-specific models, and a narrow near-field focal advantage
erodes quickly under position and orientation error, so geometry-aware robust
formulations are essential.
\item \emph{Information.} Placing a pinch against Eve or a warden requires its
location, and sensing-assisted warden detection and tracking
\cite{PASS_Covert_He2025,PASS_Covert_Jiang2026_Alt} can supply it.
\item \emph{Adversary.} Users on one waveguide are each other's potential
eavesdroppers, which makes internal eavesdropping structural, while
interception of the guided signal needs an explicit access model.
Attacker-side PASS models, SKG, authentication, and security measurements
remain open.
\end{itemize}

\begin{table*}[t]
	\centering
	\caption{\normalfont\scshape Summary of PASS-Enabled PLS Studies
		(Section~\ref{sec:pass})}
	\label{tab:pass_lit}
	\renewcommand{\arraystretch}{1.0}
	\setlength{\tabcolsep}{2.0pt}
	\fontsize{6.5}{7.6}\selectfont
	\begin{tabular}{|
			>{\raggedright\arraybackslash}p{0.95cm}|
			>{\raggedright\arraybackslash}p{4.20cm}|
			>{\raggedright\arraybackslash}p{1.65cm}|
>{\centering\arraybackslash}p{0.52cm}|
			>{\raggedright\arraybackslash}p{3.65cm}|
			>{\raggedright\arraybackslash}p{6.04cm}|}
		\hline
		\cellcolor{myblue}\textbf{Ref.} &
		\cellcolor{myblue}\textbf{Scenario (PASS side; channel; adversary)} &
		\cellcolor{myblue}\textbf{Adversary knowledge} &
\cellcolor{myblue}\textbf{Time} &
		\cellcolor{myblue}\textbf{Metric / method} &
		\cellcolor{myblue}\textbf{Principal finding} \\
		\hline\hline
		\multicolumn{6}{|l|}{\cellcolor{gray!15}\textit{Secrecy performance analysis (Sec.~\ref{sec:pass_secrecy_analysis})}} \\
		\hline
		\cite{PASS_Secrecy_Badarneh2026} & Single PA on lossless waveguide; single Eve & Eve location & N & Avg.\ secrecy cap., SPSC, SOP / closed form & SOP improves as PA height above Bob decreases; Eve location offset degrades Eve SNR \\
		\hline
		\cite{PASS_Secrecy_Cengiz2026} & MISOSE; AN beamforming; outdated/quantized CSI & Eve mobility & P & Secrecy rate degradation vs FPA / MC sim. & $\ge$34\% smaller relative degradation than FPA under outdated CSI; 13--22\% under quantized feedback \\
		\hline
		\cite{PASS_Secrecy_Pakravan2026} & Single PA; position activation uncertainty & Statistical & N & SOP (Gaussian copula) / closed-form approx. & PASS retains positive secrecy margin under spatial inaccuracy; copula captures SNR dependence \\
		\hline
		\cite{PASS_Secrecy_Zhang2026_Alt} & PA with in-waveguide attenuation; single Eve & Eve location & N & SOP, ergodic secrecy cap.\ bounds / closed form & Lossy-guide model shifts optimal PA position; PASS still outperforms FPA \\
		\hline
		\cite{PASS_Secrecy_Chi2025} & PA-NOMA; near user as internal Eve; SIC decoding & Statistical & N & SOP / closed form; flexible coupling-length model & Flexible PA power model reduces internal leakage beyond equal/proportional strategies \\
		\hline\hline
		\multicolumn{6}{|l|}{\cellcolor{gray!15}\textit{Secrecy-oriented PA placement, beamforming, and power allocation (Sec.~\ref{sec:pass_secure_design})}} \\
		\hline
		\cite{PASS_Secrecy_Zhu2026} & Single/multi-waveguide, AN, WD and WM architectures; single Eve & Perfect & N & Secrecy rate / PAST, SCA, PSO & WM provides higher stability; PAST efficient for even/large PA count; WD scalable alternative \\
		\hline
		\cite{PASS_Secrecy_Wang2026} & Multi-PA, discrete positions; coalition game; single Eve & Perfect & N & Secrecy rate / Shapley value coalition algorithm & Shapley-based activation outperforms coalition-value solutions; quantifies each PA's marginal gain \\
		\hline
		\cite{PASS_Secrecy_Papanikolaou2025} & MIMO multi-waveguide, AN, ellipsoidal Eve-CSI uncertainty; DNN optimizer & Bounded error & N & Secrecy rate / AO, DNN-aided joint optimizer & Closed-form single-waveguide solution; DNN achieves near-optimal SR at reduced complexity \\
		\hline
		\cite{PASS_Secrecy_Zhao2026} & Multi-waveguide, multi-antenna Eve, AN, blockage; geometry uncertainty & Bounded error & N & Sum rate under secrecy / BCD, MM, S-procedure & Higher sum rate than FPA under secrecy constraints; blockage modeling affects the design \\
		\hline
		\cite{PASS_Secrecy_Zhong2026} & PA-IDM: index + directional modulation, AN; single Eve & Angular sector & N & Sidelobe level, BER at Eve / beamforming & Information embedded in baseband symbols and receiver indices; sidelobes suppressed toward Eve \\
		\hline
		\cite{PASS_Secrecy_Bao2026} & RIS far-field + PA near-field cascaded; single Eve & Perfect & N & Sum secrecy rate / damped AO (DAO) & Joint far-to-near-field optimization yields significant SR gain; monotonic DAO convergence \\
		\hline
		\cite{PASS_Secrecy_Zhang2026} & UAV-PASS; joint trajectory + PA positions + power; single Eve & Perfect & P & Average secrecy rate / CPA, SCA & Higher ASR than fixed-array and uniformly distributed systems; joint optimization critical \\
		\hline
		\cite{PASS_Secrecy_Musri2025} & Multi-PA, dynamic geometry; probabilistic reliability and secrecy & Location uncertainty & P & SOP, secrecy rate / MAML meta-learning & Outperforms Reptile, non-meta RL, and static placement; fast few-shot adaptation \\
		\hline
		\cite{PASS_Foundation_Fan2025} & Two-way indoor secure link; active + passive threats & Bounded error & P & Secrecy rate under two-way architecture / robust AO & PA repositioning counters both eavesdropping and active attacks; LoS creation key \\
		\hline\hline
		\multicolumn{6}{|l|}{\cellcolor{gray!15}\textit{Multiuser secure PASS: NOMA, internal eavesdropping, and multicast (Sec.~\ref{sec:pass_multiuser})}} \\
		\hline
		\cite{PASS_Secrecy_Wang2026_NOMA} & Downlink NOMA; near user as internal Eve; SIC & Perfect (power-gain CSI) & N & Secrecy rate / closed-form power alloc., element-wise PA position & PA significantly improves NOMA secrecy over FPA; closed-form power allocation tractable \\
		\hline
		\cite{PASS_Secrecy_Shan2026} & Single/multi-group multicast; non-colluding Eves & Perfect & N & Secrecy multicast rate / SDR, Dinkelbach-ADMM, MM, SOCP & PASS advantage widens with service region and Eve density; SOCP comparable to SDR at lower cost \\
		\hline\hline
		\multicolumn{6}{|l|}{\cellcolor{gray!15}\textit{Covert communications (Sec.~\ref{sec:pass_covert})}} \\
		\hline
		\cite{PASS_Covert_Jiang2026} & Multi-waveguide, multi-PA; single warden & Warden position region & N & Covert rate under DEP / PSO & MWMP outperforms SWSP; upper bound on warden beam gain eliminates position from objective \\
		\hline
		\cite{PASS_Covert_Jiang2026_Alt} & Multi-PA; EKF warden tracking; DRL PA control & Warden trajectory & P & Covert rate under DEP / EKF + DRL & EKF accurately tracks warden CSI; DRL beats greedy and search-based methods \\
		\hline
		\cite{PASS_Covert_Agullana2026} & Multi-waveguide NF; worst-user covert rate; single warden & Warden position region & N & Covert rate under KL constraint / NSGA-II + SCA-SOCP & 17--18\,bit/s/Hz gain over ULA; no AN needed; robust to coupling length variation \\
		\hline
		\cite{PASS_Covert_He2026} & Dual-waveguide; distributed cooperative wardens (majority vote) & Warden channels & N & Covert rate under system-level DEP / MM-BCD-SCA & Closed-form warden DEP via PGF-ESP; cooperative wardens sharply reduce covert rate \\
		\hline
		\cite{PASS_Covert_Wang2026} & Uplink covert backscatter; energy harvesting; random warden & Warden statistics & N & Uplink covert rate / AO (power + position) & PA resolves double near-far problem; improves DL harvesting and UL covert rate jointly \\
		\hline
		\cite{PASS_Covert_He2025} & PA-ISAC covert multicast; sensing detects warden & Statistical & N & Covert multicast rate / sensing-aided design & Sensing signals detect the warden before transmission; dual use of ISAC beam for covertness \\
		\hline\hline
		\multicolumn{6}{|l|}{\cellcolor{gray!15}\textit{Secure ISAC (Sec.~\ref{sec:pass_isac})}} \\
		\hline
		\cite{PASS_SecureISAC_Illi2026} & DFRC BS, multi-waveguide; sensing malicious targets; AN & Perfect & N & Sensing performance under secrecy and power / PA loc.\,opt.\,+ SDR & PA locations set first; AN covariance maximizes sensing; outperforms ULA at equivalent power \\
		\hline
		\cite{PASS_SecureISAC_Li2026} & PA array partitioned into Tx/Rx; DQN partitioning; AN; single Eve & Perfect & N & Secrecy sum rate under sensing constraint / SDR, DQN & 35.72\% SSR gain; 69.70\% antenna reduction; DQN beats element-wise iterative method \\
		\hline
		\multicolumn{6}{|>{\raggedright\arraybackslash}p{17.45cm}|}{%
			ADMM: alternating direction method of multipliers; AO: alternating optimization; ASR: average secrecy rate; BCD: block coordinate descent; BS: base station; CPA: constructive phase alignment; DEP: detection error probability; DNN: deep neural network; DRL: deep reinforcement learning; DQN: deep Q-network; EKF: extended Kalman filter; MAML: model-agnostic meta-learning; MC: Monte Carlo; MISOSE: multiple-input single-output single-eavesdropper; MM: majorization--minimization; MWMP: multi-waveguide multi-PA; NF: near field; NSGA-II: non-dominated sorting genetic algorithm II; PAST: PA-wise successive tuning; PGF-ESP: probability-generating-function / elementary-symmetric-polynomial; PSO: particle swarm optimization; RL: reinforcement learning; SCA: successive convex approximation; SDR: semidefinite relaxation; SOCP: second-order cone programming; SOP: secrecy outage probability; SPSC: strictly positive secrecy capacity probability; SR: secrecy rate; SSR: secrecy sum rate; SWSP: single-waveguide single-PA; Tx/Rx: transmit/receive; UL/DL: uplink/downlink; WD: waveguide division; WM: waveguide multiplexing. Time: as in Table~\ref{tab:ma_lit_passive}.%
		} \\
		\hline
	\end{tabular}
	\vspace{-0.25cm}
\end{table*}

\section{Cross-Technology Synthesis and Synergies with 6G Enablers}
\label{sec:cross_technology}
This section folds the three reviews along the threat axis to state which
family fits which security problem, and then examines how SRAs interact with
RIS, ISAC, and near-field transmission, and closes with a reporting protocol along the three axes.

\subsection{Comparative Architecture--Threat Mapping: Which SRA for Which Security Challenge?}
\label{sec:synthesis_comparison}
Table~\ref{tab:arch_threat_matrix} records, for each threat, the mechanism
on the space axis, the dominant time-related impairment, and the adversary
information required. Against passive eavesdropping, MA is
strongest when the Bob--Eve angular separation is small and the channel rich,
with gains that saturate beyond about four to six wavelengths in the far field
\cite{MA_Secrecy_Cheng2024,MA_Secrecy_Ma2025}. FAS supports statistical
analysis, with block-correlation models that express aperture,
port count, and SOP in closed form
\cite{FAS_Secrecy_RostamiGhadi2024,FAS_Foundation_RamirezEspinosa2024}. PASS
fits indoor or quasi-static deployments where a pinch can alter path loss and
LoS structure \cite{PASS_Secrecy_Zhu2026,PASS_Secrecy_Zhao2026}. All three share
one bottleneck on the information axis: passive secrecy gains depend on Eve
CSI that a silent Eve never emits.

The Eve-knowledge and Time columns of Tables~\ref{tab:ma_lit_passive},
\ref{tab:ma_lit_other}, and~\ref{tab:pass_lit} record these assumptions study
by study, so the reader can see which designs rely on perfect adversary CSI
and which treat reconfiguration as instantaneous. The designs that model
reconfiguration time show what a snapshot leaves out. Position prediction
offsets slow mechanical movement on a vehicular link
\cite{MA_Secrecy_Wang2026_Alt}, a multi-slot MA trajectory is optimized
against a warden \cite{MA_Covert_Xie2025}, and positions follow a slower
timescale than the receive beamformer under unknown jammers
\cite{MA_AntiJam_Chen2026}.

For covert communication, all three families suppress energy at a warden but
differ in mechanism and reach. MA creates a spatial null whose depth is set by
the Bob--Willie angular difference and the element count
\cite{MA_Covert_Liu2025,MA_Covert_Wang2025}, 
FAS jointly optimizes antenna configuration and transmission parameters
to reduce distinguishability at Willie
\cite{FAS_Covert_Yao2025,FAS_Covert_Li2026}, and PASS
has the largest spatial reach, since placing a pinch near Bob resolves the
``warden better than Bob'' geometry that defeats far-field beamforming
\cite{PASS_Covert_Jiang2026,PASS_Covert_Agullana2026}. Against jamming, the families act at different points of the link. MA
repositions receive antennas to null jammers
\cite{MA_AntiJam_Tang2025,MA_AntiJam_Zhang2026}, FAS switches ports away from
the jammer footprint \cite{FAS_AntiJam_Guo2026,luo2025fluid,guo2026dual}, and
PASS repositions pinches against active attacks \cite{PASS_Foundation_Fan2025},
whereas jammers that adapt to these changes define the open problem. In secure
ISAC, MA shapes the aperture to
separate sensing and secrecy beams
\cite{MA_SecureISAC_Cao2026,MA_SecureISAC_Chen2025}, FAS treats the port configuration as part of the secure ISAC precoder and
supports learning-based covert ISAC control
\cite{FAS_SecureISAC_Salem2026,FAS_SecureISAC_Zhang2025,FAS_Covert_Shi2026}, and PASS
provides distributed near-field sensing with pinches close to a user or target
\cite{PASS_SecureISAC_Illi2026,PASS_SecureISAC_Li2026}. 
Conventional secure-ISAC tools, namely AN-shaped sensing
\cite{ISAC_Foundation_Zou2024}, sensing-assisted adversary estimation
\cite{ISAC_Foundation_Su2024_ISAC}, and joint sensing and covertness
constraints \cite{ISAC_Foundation_Wu2025}, already support MA and PASS designs
\cite{MA_SecureISAC_Chen2026_Sensing,PASS_Covert_Jiang2026_Alt,PASS_Covert_He2025}.
Sensing reveals an adversary's location or channel parameters but not its
complete channel or receiver capability, so the remaining challenge is to
carry sensing uncertainty and control delay into the security constraints. 
For SKG and authentication, correlated FAS ports can be probed reciprocally
and the port sequence can serve as shared randomness
\cite{FAS_SecretKey_Huang2026,guo2025fluidkey}, MA movement refreshes the
channel samples from which keys are drawn \cite{MA_SecretKey_Matsumine2026},
and near-field reciprocity could give PASS geometry-dependent channel
signatures that are hard for Eve to reconstruct.
\begin{table*}[t]
\centering
\caption{\normalfont\scshape Architecture--Threat Synthesis Along the Space, Time, and Information Axes (Section~\ref{sec:synthesis_comparison})}
\label{tab:arch_threat_matrix}
\renewcommand{\arraystretch}{1.12}
\setlength{\tabcolsep}{2.5pt}
\scriptsize
\begin{tabular}{|
>{\raggedright\arraybackslash}p{1.55cm}|
>{\raggedright\arraybackslash}p{5.25cm}|
>{\raggedright\arraybackslash}p{5.25cm}|
>{\raggedright\arraybackslash}p{5.25cm}|}
\hline
\cellcolor{myblue}\textbf{Axis} &
\cellcolor{myblue}\textbf{Movable Antenna (MA)} &
\cellcolor{myblue}\textbf{Fluid Antenna System (FAS)} &
\cellcolor{myblue}\textbf{Pinching-Antenna System (PASS)} \\
\hline\hline
\multicolumn{4}{|l|}{\cellcolor{gray!15}\textit{Passive eavesdropping}} \\
\hline
Space &
Bob--Eve correlation minimization by continuous positioning
\cite{MA_Secrecy_Cheng2024,MA_Secrecy_Hu2024,MA_Secrecy_Zhu2026} &
Port weakly correlated with Eve, closed-form SOP under port correlation
\cite{FAS_Secrecy_RostamiGhadi2024,FAS_Secrecy_Ghadi2025,FAS_Secrecy_Zheng2025} &
Path-loss asymmetry with a pinch near Bob
\cite{PASS_Secrecy_Zhu2026,PASS_Secrecy_Zhao2026,PASS_Secrecy_Papanikolaou2025} \\
\hline
Time &
Mechanical latency, position error &
Switching loss, correlation-model accuracy &
In-waveguide attenuation, near-field phase sensitivity \\
\hline
Information &
Instantaneous or statistical Eve CSI, or an Eve location region &
Statistics suffice for outage, instantaneous CSI for joint design &
Eve location for the focal point, bounded location error \\
\hline\hline
\multicolumn{4}{|l|}{\cellcolor{gray!15}\textit{Covert communication}} \\
\hline
Space &
Spatial null toward the warden, also from UAV platforms
\cite{MA_Covert_Liu2025,MA_Covert_Wang2025,MA_Covert_Xie2025} &
State randomization and trajectory-embedded index modulation
\cite{FAS_Covert_Yao2025,FAS_Covert_Li2026,FAS_Covert_Liu2026} &
Near-field minimum at the warden, resolving warden-better-than-Bob geometry
\cite{PASS_Covert_Jiang2026,PASS_Covert_Agullana2026,PASS_Covert_He2026} \\
\hline
Time &
Movement latency against warden agility &
Port-sequence predictability, switching noise &
Cooperative wardens, near-guide radiative signature \\
\hline
Information &
Warden angle or channel &
Warden noise level, port statistics &
Warden location, bounds for position uncertainty \\
\hline\hline
\multicolumn{4}{|l|}{\cellcolor{gray!15}\textit{Anti-jamming}} \\
\hline
Space &
Receive repositioning to null jammers
\cite{MA_AntiJam_Tang2025,MA_AntiJam_Zhang2026,MA_AntiJam_Chen2026} &
Port selection away from the jammer footprint
\cite{FAS_AntiJam_Guo2026,luo2025fluid,guo2026dual} &
PA repositioning against active attacks \cite{PASS_Foundation_Fan2025} \\
\hline
Time &
Mechanical latency against jammer agility &
Switching speed against fast hopping jammers &
Guide-access threats need an attack model \\
\hline
Information &
Jammer channel or sample covariance &
Jammer statistics or cross-state comparison &
Jammer location relative to the guide \\
\hline\hline
\multicolumn{4}{|l|}{\cellcolor{gray!15}\textit{Secure ISAC}} \\
\hline
Space &
Aperture shaping separates sensing and secrecy beams
\cite{MA_SecureISAC_Cao2026,MA_SecureISAC_Chen2025,MA_SecureISAC_LeHung2025} &
Port configuration as part of the secure precoder, learning-based covert ISAC
\cite{FAS_SecureISAC_Salem2026,FAS_SecureISAC_Zhang2025,FAS_Covert_Shi2026} &
Distributed near-field sensing near targets
\cite{PASS_SecureISAC_Illi2026,PASS_SecureISAC_Li2026,PASS_Covert_He2025} \\
\hline
Time &
Sensing floor reduces secrecy DoF &
Mixed discrete--continuous complexity &
Broad illumination versus narrow focus \\
\hline
Information &
Eve location or beampattern floor &
Target channel, warden detector model &
Eve and target locations \\
\hline\hline
\multicolumn{4}{|l|}{\cellcolor{gray!15}\textit{Secret-key generation and authentication}} \\
\hline
Space &
Fresh channel sample per movement step \cite{MA_SecretKey_Matsumine2026} &
Reciprocal port-dependent observations
\cite{FAS_SecretKey_Huang2026,guo2025fluidkey} &
Near-field phase and range as a key source \\
\hline
Time &
Slow movement limits the key rate &
Switching transients contaminate probing &
Reciprocity calibration and stationarity \\
\hline
Information &
Eve correlation must be modeled &
Eve correlation and public configurations &
Joint model of legitimate and adversarial observations \\
\hline
\end{tabular}
\vspace{-0.2cm}
\end{table*}

\subsection{Hybrid SRA Paradigms and the Fluid-Reconfigurable Continuum}
\label{sec:synthesis_hybrid}
The MA and FAS labels can be read as one
continuous-position-control framework, and the covert design of
\cite{MAFAS_Covert_Jia2026} uses ``FAS/MA'' interchangeably for a single
position variable. Mechanically repositioned radiators, dense ports, and
electronically reconfigured pixels differ in feasible set, actuation speed,
and calibration overhead, that is, on the space and time axes, so a
classification should follow these rather than nomenclature. Genuine hybrids,
in which slow MA positioning selects an aperture region, fast FAS switching
handles short-term fading, and distributed PASS radiators provide coverage,
would require a multi-timescale controller with a common
calibration model.

Fluid reconfigurable intelligent surfaces (FRISs) extend port selection to
the reflecting surface, and element repositioning reduces secrecy outage
relative to a fixed-geometry RIS at the cost of joint beam and placement design
\cite{FRIS_Foundation_DavidVegaSanchez2026,FRIS_Foundation_Kaveh2026}. A joint
SRA-transmitter and FRIS-environment architecture remains open.
\subsection{Interplay and Joint Design with Reconfigurable Intelligent Surfaces}
\label{sec:synthesis_ris}
RIS and SRA offer complementary reconfigurability. An RIS controls
reflections at an environment-side surface \cite{RIS_Foundation_Khoshafa2025,RIS_Foundation_Kaur2024},
whereas MA, FAS, and PASS change the transceiver's radiation or reception point,
so a joint design can let the RIS create a favorable global geometry while the
SRA searches for the local state that maximizes the Bob--Eve contrast. Joint
designs exist for MA \cite{MA_Secrecy_Li2026_RIS,MA_SecureISAC_Cao2026,MA_Covert_Xie2025},
FAS \cite{FAS_Secrecy_Zheng2025,FAS_Covert_Li2026}, and PASS
\cite{PASS_Secrecy_Bao2026}. The enlarged configuration space raises training,
estimation, and calibration costs, and without accurate cascaded models joint
reconfiguration can amplify uncertainty. An adversary that also controls a
reconfigurable surface is an open threat model.

\subsection{Near-Field Physical-Layer Security: SRA as a Native Wavefront Enabler}
\label{sec:nearfield_pls}
Near-field propagation adds the range dimension to the angular discrimination
available in the far field. Spherical-wave beamfocusing can serve Bob while
suppressing an Eve at a different distance on the same bearing, a capability
that far-field beamforming cannot replicate. The near-field PLS toolkit
includes robust beamforming under location uncertainty
\cite{NearField_Foundation_Zhou2026}, beamfocusing with extremely large arrays
\cite{NearField_Foundation_Ferreira2024,NearField_Foundation_Hu2024}, and
sensing-aided tracking of mobile eavesdroppers
\cite{NearField_Foundation_Xu2025}.

SRA is a native near-field enabler because it changes the sampled or
radiated wavefront directly. PASS suits near-field operation because its
waveguide-distributed radiators span an aperture large relative to the
propagation distance \cite{PASS_Covert_Agullana2026,PASS_Secrecy_Papanikolaou2025},
whereas MA and FAS reach the near field through aperture-scale MA arrays
that provide range-selective secrecy \cite{MA_Secrecy_Ma2025,MA_Secrecy_Wang2026}
and FAS port selection under near-field correlation
\cite{FAS_Secrecy_Chen2026}. A unified near-field SRA wiretap model with
spherical propagation, non-stationary visibility, mutual coupling, wideband
focusing, position error, and an Eve moving in angle and range is
needed.

\subsection{Reporting Security Claims Along the Three Axes}
\label{sec:sti_reporting}
A secrecy gain obtained under one geometry, timing assumption, and level of
Eve knowledge does not transfer to another, so these conditions must be stated
explicitly. We propose that an SRA security study report the following items.
\begin{itemize}
\item \emph{Space.} The feasible-set size in wavelengths and the Bob--Eve
separation at which the gain is evaluated. In Fig.~\ref{fig:reconfig_gain},
the same feasible set loses between one third and one half of its gain factor
when Eve moves from 0.2 to 2.5\,m away from Bob. The benchmark should include
an FPA with additional transmit power, since the power an FPA needs to match
the SRA secrecy rate reveals whether the gain comes from geometry or from SNR.
\item \emph{Time.} The complete update latency, covering acquisition,
computation, actuation, and settling, compared with the channel coherence
time, Eve's motion, and, for covert links, the warden observation window.
Security should be evaluated during the transition between configurations as
well as at the final one, as argued in
Section~\ref{sec:reconfiguration_dynamics}.
\item \emph{Information.} The Eve-knowledge level among cases (i)--(v) of
Section~\ref{sec:pls_metrics}, the mechanism that supplies it, and the
coverage of any uncertainty region on errors not used in the design. A tail
metric such as the fifth-percentile secrecy rate should accompany the
predicted rate, since in Fig.~\ref{fig:viiia_ma_information} a point-estimate
design predicts 7.39\,bit/s/Hz but delivers a fifth-percentile rate of
2.45\,bit/s/Hz.
\item \emph{Adversary.} Whether Eve, the warden, or the jammer can
reconfigure, with which aperture, information, and response time, and whether
the reported rate holds against the adversary's best feasible response, as
discussed in Section~\ref{sec:attacker_reconfiguration}.
\item \emph{IoT cost.} The energy and time per reconfiguration at the device
and the hardware added to it, because a gain that requires a motor or a large
port count at a battery-powered sensor does not transfer to the device side
(Section~\ref{sec:sra_hardware}).
\end{itemize}
The Eve-knowledge and Time columns of Tables~\ref{tab:ma_lit_passive},
\ref{tab:ma_lit_other}, and~\ref{tab:pass_lit} apply the information and time
items of this protocol to the reviewed studies. The two experiments of this
survey can serve as reference benchmarks. The position-only link of
Fig.~\ref{fig:reconfig_gain}, with one radiating point and neither beamforming
nor AN, compares the space item across families on equal terms, and the
held-out calibration test of Fig.~\ref{fig:viiia_ma_information} checks the
information item for any uncertainty model before it enters a robust design.

\subsection{Design Guidance for Representative IoT Scenarios}
\label{sec:sti_iot_guidance}
The three axes translate into concrete choices for four representative IoT
scenarios, in which the binding axis decides the family and the side of the
link that carries it.

\emph{Indoor industrial IoT.} Sensors in a factory hall or a warehouse are
mostly static, and an eavesdropper can sit within a few meters of them. The
space axis is binding, and a PASS along the ceiling supplies the meter-scale
geometry that a device aperture lacks \cite{PASS_Secrecy_Wang2025}. The same
deployment can sense, locating a warden before the covert link is configured
\cite{PASS_Covert_He2025} and tracking a moving one
\cite{PASS_Covert_Jiang2026_Alt}, but its shared guide makes co-served devices
internal eavesdroppers \cite{PASS_Secrecy_Chi2025}.

\emph{Low-altitude IoT.} On air-to-ground links, the time axis is binding. A
UAV trajectory changes the geometry over seconds at a high energy cost,
whereas MA repositioning takes milliseconds to seconds
\cite{MA_Secrecy_Li2026}, so the two should be designed jointly as slow and
fast variables \cite{MA_Secrecy_Zhai2026}. FAS at the ground node extends the
same reasoning to anti-jamming by exploiting the geometry of aerial links
\cite{FAS_AntiJam_Guo2026}.

\emph{Battery-powered and backscatter sensors.} The information axis is
binding, since a passive Eve near a cheap sensor emits nothing to estimate and
the sensor cannot afford movement. Designs that need no Eve CSI fit best,
such as a Bob-only MA design with AN at the AP
\cite{MA_Secrecy_Cheng2025}, receiver-side FAS control of residual friendly
jamming \cite{FAS_Secrecy_Joe2026}, and a reader-side PASS for covert
backscatter \cite{PASS_Covert_Wang2026}.

\emph{Massive access with NOMA.} A co-scheduled device that performs SIC is an
internal eavesdropper whose channel the network knows. The information axis is
then relaxed, and the space axis decides how well the positions separate the
near and far users \cite{PASS_Secrecy_Wang2026_NOMA,MA_Secrecy_Lou2026}. With
wireless-powered devices, port selection must also respect the
energy-harvesting constraint \cite{FAS_Secrecy_Ghadi2025_NOMA}.

\section{Open Challenges and Future Directions}
\label{sec:open_challenges}

The open problems are ordered along the three axes. Information comes first
because it bounds every reported gain, followed by the adversary that
reconfigures, timing, and impairments, and then by IoT-scale networks, the
remaining PLS services, and validation.

\subsection{Information: Eve CSI Is the Fundamental Bottleneck}
\label{sec:eve_csi_challenge}
Every reviewed SRA secrecy gain rests on some assumption about Eve. Across the assumed CSI levels, three requirements remain unresolved. These are justification of the assumed information, calibration of its uncertainty, and validation of its channel implications at every selected configuration. When Eve supplies no pilots, statistical or regional assumptions need independent support, so research priorities include validating channel statistics across candidate positions, testing outage predictions under correlation mismatch, and comparing against Bob-only transmission with AN to quantify what additional Eve information buys under matched propagation assumptions.

Sensing is the most promising source of that information, but the uncertainty it delivers is not yet calibrated. CRB-based angular intervals \cite{ISAC_Foundation_Su2024_ISAC} and EKF-based angle and range intervals \cite{NearField_Foundation_Xu2025} require coverage checks for the implemented estimator, since neither certifies coverage under estimator bias, missed detections, or model mismatch. Geometry-aware designs face the same issue in the near field, where existing bounds account for Eve's position and orientation errors but leave blockage uncertainty outside the model \cite{PASS_Secrecy_Zhao2026}, and where finite spatial sampling can miss leakage peaks while loose channel-error bounds waste rate \cite{NearField_Foundation_Zhou2026}.

\begin{figure}[t]
\centering
\vspace{0.1cm}
\includegraphics[width=\columnwidth]{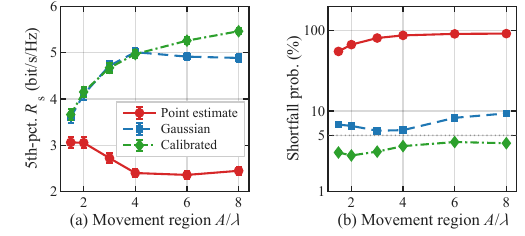}
\captionsetup{justification=raggedright}
\caption{Effect of Eve-angle uncertainty on the MA example of Fig.~\ref{fig:ma_example}. (a)~Mean fifth-percentile secrecy rate. (b)~Probability of a shortfall exceeding 0.1\,bit/s/Hz.}
\vspace{-0.3cm}
\label{fig:viiia_ma_information}
\end{figure}

Fig.~\ref{fig:viiia_ma_information} quantifies this gap on the example of Fig.~\ref{fig:ma_example}. The estimated Eve LoS angle is $5^\circ$, and the angular error follows a zero-mean two-component Gaussian mixture whose components have standard deviations of $1^\circ$ and $4^\circ$ with probabilities of 0.9 and 0.1, respectively. The Gaussian interval assumes the $1^\circ$ component, the calibrated interval uses 10,000 independent errors, and both target 95\% coverage. All designs use multi-start sequential quadratic programming under the same power and spacing constraints and are evaluated on 20,000 held-out errors over 200 channel realizations. Fig.~\ref{fig:viiia_ma_information}(a) reports the mean per-channel fifth-percentile secrecy rate, and Fig.~\ref{fig:viiia_ma_information}(b) reports the probability of falling more than 0.1\,bit/s/Hz below each design's own predicted rate or robust design target. Error bars in both panels are pointwise 95\% intervals. At $A=8\lambda$, the point-estimate design predicts 7.39\,bit/s/Hz on average, but its mean fifth-percentile rate is only 2.45\,bit/s/Hz. A nominal 95\% Gaussian interval covers only 89.23\% of held-out errors, whereas calibration raises the coverage to 95.27\% and the fifth-percentile rate from 4.89 to 5.46\,bit/s/Hz, and lowers the shortfall probability from 9.36\% to 3.99\%. With the error distribution unchanged, enlarging $A$ from $1.5\lambda$ to $8\lambda$ lowers the point-estimate design's fifth-percentile rate from 3.06 to 2.45\,bit/s/Hz but raises that of the calibrated design from 3.66 to 5.46\,bit/s/Hz, because the position-dependent phases in \eqref{eq:ma_channel} make the channel uncertainty induced by an angular error depend on the configuration. Therefore, information sufficient to compute a configuration does not justify its secrecy prediction. Sensing-derived regions must be validated for coverage before they enter robust designs.

Research directions include choosing probing configurations for the
reduction in leakage uncertainty they achieve, calibrating the resulting
regions on measurements with known target states, and PASS uncertainty models
that jointly cover position, orientation, and blockage. A secrecy guarantee
requires explicit coverage assumptions, and detecting a reflecting object does
not by itself establish its eavesdropping capability. In IoT, where
infrastructure can sense but devices cannot, the natural division of labor is
sensing-assisted localization at APs and waveguides combined with
statistics-based protection at the device.

\subsection{Adversary: The Attacker Reconfigures Too}
\label{sec:attacker_reconfiguration}
\begin{figure*}[t]
\centering
\includegraphics[width=\textwidth]{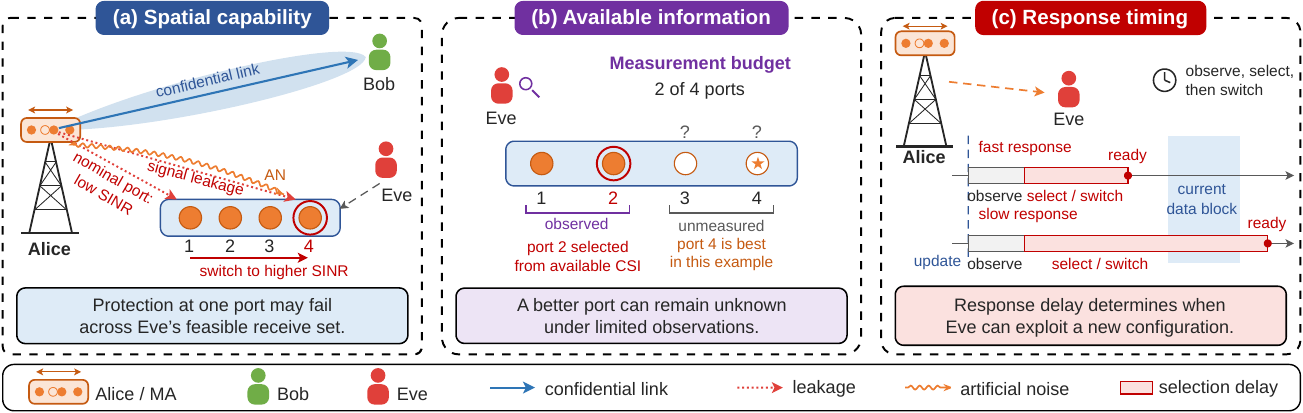}
\captionsetup{justification=raggedright,singlelinecheck=false}
\caption{Attacker-side spatial reconfigurability. (a)~Port switching by Eve under a fixed defensive transmission. (b)~Port selection from partial CSI. (c)~Timing of Eve's response to a defensive update.}
\label{fig:viiib_adversarial_adaptation}
\end{figure*}

Fig.~\ref{fig:viiib_adversarial_adaptation} separates the three requirements of an effective spatial attack. These are a favorable feasible configuration, sufficient information to identify it, and time to apply it. The port rankings and timing intervals in the figure are conceptual examples, not results from the cited studies. The FAS-Eve analyses fix Eve's receive selection by SNR \cite{FAS_Secrecy_RostamiGhadi2024,FAS_Secrecy_Ghadi2025,FAS_Secrecy_Zheng2025}. In Fig.~\ref{fig:viiib_adversarial_adaptation}(a), under the same defensive transmission, Eve switches from a nominal low-SINR port to a more favorable one, because the leakage and AN it receives depend on its receive configuration. The open problem is joint spatial and AN protection against an Eve that selects by SINR, as in Fig.~\ref{fig:viiib_adversarial_adaptation}(a). The AN-avoidance mechanism of \cite{FAS_Secrecy_Tang2023} is equally available to Eve, and \eqref{eq:ma_sinr}--\eqref{eq:ma_corr} imply that an accessible Eve channel aligned with Bob's defeats null-space AN, with zero secrecy if its gain-to-noise ratio reaches Bob's. Evaluating \eqref{eq:secrecy_rate} against Eve's best feasible response for each defensive choice yields a simple ordering. Enlarging Eve's action set cannot increase the optimized worst-case secrecy rate, and for a fixed defensive policy the SOP in \eqref{eq:sop} cannot decrease. Therefore, capability-dependent benchmarks should distinguish correlated single-port selection from simultaneous multiport combining and account for aperture, RF chains, and hardware losses. RIS control or PASS guide access must be stated explicitly, since the RIS zones directed toward Bob and Eve in \cite{FAS_Secrecy_Zheng2025} do not represent an exclusively defender-controlled surface.

Capability is not information. In Fig.~\ref{fig:viiib_adversarial_adaptation}(b), Eve selects port 2 from two measured ports although the unmeasured port 4 is best, whereas \cite{FAS_Secrecy_RostamiGhadi2024} grants Eve full CSI for best-port selection. Learning-aided port selection from limited observations \cite{FAS_Foundation_Chai2022_PortSelection} shows that spatial correlation lets a receiver predict unmeasured ports, so partial observations do not confine Eve to measured ones. For an MA jammer, the interference surrogate used in \cite{MA_Secrecy_Maghrebi2025} when BS--user CSI is unavailable does not yield an equivalent reduction of the victim's rate after adaptation, as \eqref{eq:ma_jam} makes clear. For a warden, the FAS energy detector of \cite{FAS_Covert_Ghadi2025_Warden} would need joint port acquisition and detector design under \eqref{eq:covertness} once observations are finite. The research problem is to characterize the gap between fully informed responses and attacks based on limited measurements or prediction, with leakage, victim-rate degradation, and detection error evaluated against observation budgets.

When both sides reconfigure, as in the strategic model of \cite{MA_AntiJam_Hu2026}, defensive commitment, simultaneous decisions, and repeated adaptation require distinct observation and decision-order assumptions. Alternating optimization over nonconvex spatial constraints is not a proof of a saddle point. Fig.~\ref{fig:viiib_adversarial_adaptation}(c) adds timing. After a defensive update, a fast Eve response is ready before the current data block and a slow one only after it. After Alice changes configuration, Eve must observe, select, and switch before its new receive action is available, and a slow update does not itself establish secrecy because Eve still receives through its previous configuration. The microsecond switching of the pixel FAS in \cite{FAS_Foundation_Zhang2025} establishes a switching capability, not the duration of an adversary's complete response. The open problem is to determine when an adversary can identify and exploit a defensive configuration before it changes again. Evaluation must distinguish worst-case protection, an established equilibrium, and measured policy performance. Acquisition, computation, and actuation costs must enter both radios' timing budgets.

\subsection{Time: Tracking Channel and Adversary Dynamics}
\label{sec:reconfiguration_dynamics}
Mechanical updates take milliseconds to seconds \cite{MA_Foundation_Shao2025_Alt2}, which can exceed the coherence time of a mobile IoT link. Prediction and two-timescale approaches leave the joint treatment of movement feasibility and evolving threats unresolved. Feng and Wu \cite{FAS_Secrecy_Feng2025} constrain displacement per slot but hold propagation parameters and Eve's channel fixed over the horizon. This limitation motivates predictive control that combines reachable trajectories with calibrated Eve uncertainty and adversarial responses. The research objective is to maintain secrecy through execution and subsequent transmission as both channels and adversaries evolve.

Hardware timescales and control overhead motivate a budget for the complete observation--decision--actuation sequence. Ismail \emph{et al.} \cite{FAS_SecureHardware_Ismail2026} report approximately 1\,ns selector delay and 11.48\,$\mu$s logistic-regression inference, which characterize separate processing stages rather than the complete update. The open problem is joint allocation of acquisition, computation, movement, and settling resources within the useful prediction horizon. Event-triggered control can schedule updates before the predicted secrecy margin is lost, accounting for concurrent operations in the timing budget.

Protection over the operating cycle requires evaluation beyond the final
configuration. The trajectory-embedded signaling of \cite{FAS_Covert_Liu2026}
shows that Eve's decoding errors under an unknown mapping differ from the
detection-error criterion in \eqref{eq:covertness}, so high Eve BER does not
establish covertness, and average secrecy does not exclude brief violations.
Learned controllers sharpen this issue. Few-shot and per-channel neural designs
\cite{PASS_Secrecy_Musri2025,PASS_Secrecy_Papanikolaou2025} need calibrated
adversary uncertainty in their constraints, an independent feasibility check
with a verified fallback at the policy output, and testing against detectors
with observation windows different from those used in training
\cite{FAS_Covert_Wang2026}.

\subsection{Robust Secrecy Under Practical Impairments}
\label{sec:practical_impairments}
Timely execution does not guarantee predicted secrecy when estimation,
positioning, propagation, or RF models misrepresent the implemented link. The
reviewed impairments are coupled, since a pinch-position error affects both
receiver channels, configuration dependent, since a favorable pinch far from
the feed spends power in the guide \cite{PASS_Foundation_Xu2026_Alt}, and
subject to a hardware floor, since the FAS-RIS-NOMA analysis of \cite{FAS_SecureHardware_Wu2026} yields a
confidential SINR ceiling that transmit power cannot remove. The joint CSI-error
and RF-distortion treatment for MA--RIS \cite{MA_Secrecy_Li2026_Hardware} has no
FAS or PASS counterpart. Robust design should choose $\mathbf{s}$ and
$\mathbf{w}$ in \eqref{eq:generic_sra_pls} under calibrated, coupled error
models and validate secrecy at the executed configuration on measurements
independent of calibration, keeping SOP and finite-blocklength secure block
error rate as distinct metrics, which matters for short IoT packets.

\subsection{Scaling to Massive, Cell-Free, and Non-Terrestrial IoT}
\label{sec:scaling_secure_networks}
Large IoT deployments distribute spatial control across antenna surfaces,
cooperating APs, and aerial or satellite paths under bounded
coordination. For 6DMA, secure configuration screening at local processors
\cite{MA_Secrecy_Qian2026,MA_Foundation_Shao2025} must identify which spatial
statistics characterize passive-Eve leakage as surfaces multiply. In cell-free
deployments, local spatial updates change the aggregate leakage and the
effectiveness of coordinated AN, and the threat model must separate external
Eves, internal eavesdropping devices, and compromised APs, which already hold
the plaintext. For aerial and satellite paths, Eve may combine observations
across changing delivery paths. The relevant trade-off relates secrecy outage
and confidential goodput to acquisition and coordination costs as the numbers
of devices, APs, or hops grow.

\subsection{Covert--Secrecy--Sensing Convergence}
\label{sec:covert_secrecy_sensing}
The open problem is to characterize jointly feasible secrecy, covertness, and
sensing requirements under shared power and aperture budgets. In the FAS
simulations of \cite{FAS_Covert_Yao2025}, the secrecy rate rises from about 3.5
to 4.1\,bit/s/Hz as the covertness tolerance grows from 0.1 to 0.5, which prices
stronger covertness, whereas \cite{PASS_Covert_He2025} uses randomly distributed
sensing power to conceal multicast data, so sensing can support covertness
rather than only compete with it. The EKF warden tracking of
\cite{PASS_Covert_Jiang2026_Alt} reaches small tracking errors in simulation,
but residual errors still leak on the true channel. Policies must schedule
probing, reconfiguration, and confidential transmission within the
observation--decision--actuation budget and set priorities
when the requirements conflict.

\subsection{Beyond Secrecy: SKG, Authentication, and Monitoring}
\label{sec:underexplored_services}
SKG, authentication, and monitoring need protocol-level
guarantees for spatial control, and they matter most for
IoT devices that cannot run public-key cryptography
\cite{PLS_Framework_IoT2019}. For SKG, FAS probing and random MA positioning
\cite{MA_SecretKey_Matsumine2026} motivate complete protocols with
quantization, reconciliation, and privacy amplification, evaluated against an
Eve that observes the states and probing messages, and reported as secret bits
per second after public-discussion leakage and reconfiguration overhead. The
central challenge is to generate fresh shared randomness without turning the
configuration sequence into an unacknowledged preshared secret. For
authentication, RIS-assisted challenge--response analysis
\cite{RIS_Authentication_Tomasin2024} and proposed FAS port-sequence
authentication \cite{PLA_Spatial_Chen2026} motivate legitimate responses that
are repeatable yet hard to predict under replay and channel drift, while FAS
channel encryption that rejects injected symbols \cite{FAS_Secrecy_Martinez2025}
does not establish identity. For proactive monitoring, the FAS monitoring design of
\cite{FAS_Foundation_Yao2024} and MA-assisted surveillance \cite{MA_Monitoring_Liao2024} motivate joint scheduling
of spatial sampling, jamming, and decoding against adaptive transmitters.

\subsection{From Theory to Practice: Prototyping and Standardization}
\label{sec:experimental_roadmap}
The implementation gap motivates security-focused SRA testbeds. A first
milestone is a calibrated platform with repeatable spatial states, measured
reconfiguration costs, and a matched fixed-configuration baseline, building on
existing MA and FAS hardware
\cite{MA_Foundation_Dong2026,FAS_Foundation_Wang2025,FAS_Foundation_Zhang2025,FAS_Foundation_Xu2025}
and on PLS demonstrated with commercial Wi-Fi equipment
\cite{PLS_Foundation_Hoseini2023}. Tests should then state the adversary's
capability and information explicitly, pair legitimate-link performance with
the relevant security criterion rather than received power or Eve BER alone,
and extend to motion, drift, and adaptive attacks while reporting confidential
goodput after control overhead. Finally, integration needs interfaces to
request and confirm spatial states, report calibration quality, and
respond when a security requirement cannot be met, within architectures
such as the learning-assisted PLS proposed for open radio access networks
\cite{PLS_Foundation_Ara2024}.

\section{Conclusion}
\label{sec:conclusion}
Spatially reconfigurable antennas turn PLS from waveform design over a given
channel into channel design, which is what IoT links need when devices are
small, eavesdroppers are passive, and adversaries sit close to the legitimate
receiver. This survey argued that the value of that freedom is set by three
defender--adversary mismatches rather than by how far an antenna can move. On
the space axis, a simple position-only comparison showed that reconfiguration
pays most when Eve is close to Bob and that transmit power cannot replace it.
On the time axis, a configuration protects only while it remains valid
against coherence, Eve motion, warden observation, and jammer adaptation. On
the information axis, a larger movement region amplifies the damage of
uncalibrated Eve information, so spatial freedom and adversary knowledge must
grow together. Read along these axes, the reviewed studies share three blind
spots, namely perfect adversary CSI, instantaneous reconfiguration, and fixed
adversaries, which the summary tables record study by study. The same axes
show that an adversary needs capability, information, and time to turn
reconfiguration against the defender. For IoT,
this places statistics-based and electronically switched protection at the
device, meter-scale and sensing-assisted protection at the infrastructure, and
calibrated adversary models, attacker-aware games, latency-aware control, and
security-focused prototypes at the top of the research agenda.
\bibliographystyle{IEEEtran}
\bibliography{reference}

\end{document}